\documentclass[11pt,a4paper]{article}
\usepackage{jheppub}       

\usepackage{bm}
\usepackage{xcolor}
\usepackage{tikz}          

\usetikzlibrary{calc,decorations.markings,decorations.pathmorphing,
                arrows.meta,positioning,fit,backgrounds,
                patterns,shapes.geometric}

\providecommand{\SGfill}{black!8}     
\providecommand{\Blobfill}{black!18}  
\providecommand{\HLcol}{black!22}     

\tikzset{
  prop/.style   = {line width=0.7pt},
  extl/.style   = {line width=0.7pt},
  dprop/.style  = {line width=0.7pt,
                   postaction={decorate,
                     decoration={markings,
                       mark=at position 0.5 with {
                         \fill[\Blobfill,draw=black,line width=0.4pt]
                           circle[radius=1.5pt];}}}},
  vtx/.style    = {circle,fill=black,inner sep=0pt,minimum size=5pt},
  blob/.style   = {circle,draw=black,fill=\Blobfill,line width=0.5pt,
                   inner sep=0pt,minimum size=9pt},
  subg/.style   = {draw=black,dashed,line width=0.6pt,rounded corners=3pt,
                   fill=\SGfill,inner sep=3pt},
  hl/.style     = {line width=4pt,\HLcol,line cap=round},
}

\newcommand{\extleg}[4]{%
  \draw[extl] #1 -- #2;%
  \ifx\relax#3\relax\else\node[font=\scriptsize,#4] at #2 {#3};\fi}

\tikzset{sqmark/.style={circle,draw=black,fill=white,line width=0.5pt,
                        inner sep=0pt,minimum size=3.4pt}}

\tikzset{
  gluon/.style = {decorate,line width=0.6pt,
                  decoration={coil,aspect=0.55,segment length=2.1mm,
                              amplitude=0.9mm}},
  ghost/.style = {line width=0.7pt,dash pattern=on 2.1pt off 1.7pt},
  quark/.style = {line width=0.8pt},
  ggvtx/.style = {circle,fill=black,inner sep=0pt,minimum size=5pt},
  ggarr/.style = {postaction={decorate,decoration={markings,
                   mark=at position 0.57 with {\arrow{Stealth[length=1.6mm]}}}}},
}

\usepackage[T2A]{fontenc}\usepackage[utf8]{inputenc}
\usepackage[english]{babel}
\usepackage{graphicx}
\usepackage{booktabs} 

\usepackage{bm}
\usepackage{mathbbol}
\usepackage{amsthm}
\usepackage{mathrsfs}
\usepackage{latexsym}
\usepackage{commath} 

\usepackage{graphicx}
\usepackage{tikz}
\usetikzlibrary{babel,arrows.meta,positioning}
\usepackage{appendix}

\usepackage{subfig}
\usepackage{subcaption}
\usepackage{xcolor}

\graphicspath{{images/}}

\newcommand{\be}{\begin{equation}}
\newcommand{\ee}{\end{equation}}

\newcommand{\benn}{\begin{equation*}}
\newcommand{\eenn}{\end{equation*}}

\newcommand{\bea}{\begin{equation}\begin{aligned}}
\newcommand{\eea}{\end{aligned}\end{equation}}

\usepackage{mathtools}

\DeclarePairedDelimiterX\braket[2]{\langle}{\rangle}{#1 \delimsize\vert #2}

\title{Cosmological Spectroscopy: From KdV Invariants to Universal Bounds on Graviton Production}

\author[a,b,c,1]{Yulia A. Ageeva}
\author[a,c,2]{and Maxim A. Stepanov}

\affiliation[a]{Institute for Nuclear Research of the Russian Academy of
  Sciences, 60th October Anniversary Prospect, 7a, 117312 Moscow, Russia}
\affiliation[b]{Institute for Theoretical and Mathematical Physics,
  M.V. Lomonosov Moscow State University, Leninskie Gory 1, 119991
  Moscow, Russia}
\affiliation[c]{Department of Particle Physics and Cosmology, Physics Faculty,
  M.V. Lomonosov Moscow State University, Leninskie Gory 1-2, 119991
  Moscow, Russia}
\emailAdd{$^1$ageeva@inr.ac.ru, $^2$stepanov.ma23@physics.msu.ru}

\abstract{
The spectrum of particles produced by an evolving Universe
does not uniquely determine its cosmological history.
Using the Korteweg--de Vries (KdV) equation and its modified
counterpart, we explicitly construct continuous families
of distinct, regular cosmological histories that generate
identical graviton spectra in general relativity.
Despite this nonuniqueness, certain geometric properties
of the cosmological history can be recovered exactly.
Through scattering trace identities, we relate logarithmic
moments of the particle-production spectra to KdV invariants
expressed as local functionals of the background geometry.
These relations lead to our principal result, a universal
lower bound on graviton production during finite contraction
and re-expansion between identical static regions. The bound
depends only on the logarithmic depth of contraction and
the total conformal duration of the evolution, independently
of the detailed scale-factor profile. We derive its sharp
form for the second logarithmic spectral moment through
a variational principle and establish the resulting bounds
on the graviton number density and the vacuum-persistence
probability. We illustrate our results using two nonsingular
bouncing cosmologies.
}

\begin{document}
\maketitle

\section{Introduction}\label{sec:intro}

\paragraph{The problem of cosmological spectroscopy.}
Recent advances in the application of AI to mathematics
and theoretical physics
\cite{Chandrasekaran:2026uzk,Liu:2026bdi,Chandra:2026njg}
have opened new opportunities for scientific research.
An important question in this context is how AI can
contribute not only to solving problems within established
theoretical frameworks but also to identifying previously
unexplored connections and developing new theoretical
approaches. They consist either in the formalization of existing theoretical constructions or in the systematic application of known mathematical methods and physical ideas in new contexts and combinations that haven't previously been explored by researchers. In a certain sense, such an endeavor reduces to identifying suitable mathematical constructions and establishing nontrivial connections between them, a search over possible solutions that is naturally suited to computational systems.

At the same time, the formulation of qualitatively new physical hypotheses and the interpretation of the physical meaning of experimental results remain the domain of human scientific creativity. Cosmology occupies a particularly prominent place in this regard: it is one of those areas of fundamental physics in which the limited availability of observational data, together with the diversity of theoretically admissible scenarios, leaves exceptionally broad scope for the formulation of new hypotheses and the interpretation of observed phenomena. One of the central challenges of modern cosmology is to develop a consistent theory of the origin and evolution of the Universe.

As is well known, the early Universe admits a broad class of theoretical descriptions, including various inflationary models \cite{Starobinsky:1980te,Guth:1980zm,Gorbunov:2011zzc,Sato1981,Linde1982} and scenarios involving genesis or a nonsingular bounce \cite{
Ageeva:2021StrongGravity,Ageeva:2022asq,Ageeva:2024knc,Mironov:2018Bounce,Mironov:2020Subluminal,Mironov:2022Disformal,Mironov:2023Stable,Mironov:2023Cartan,Mironov:2024Anisotropic,Mironov:2024TorsionNoGo,Mironov:2024HealthyTorsion,Mironov:2024Review,Volkova:2026Cuscuton,GilChoi:2025hbs,Choi:2025GenesisStarobinsky,Novello:2008ra,Lehners:2008vx,Lehners:2011kr,Battefeld:2014uga,Qiu:2011cy,Cai:2012va,Osipov:2013ssa,Qiu:2013eoa,Koehn:2013upa,Qiu:2015nha,Ijjas:2016tpn,Brandenberger:2016vhg,Ijjas:2018qbo,Dobre:2017pnt,Mironov:2019haz,Creminelli:2010ba,Creminelli:2012my,Hinterbichler:2012fr,Elder:2013gya,Pirtskhalava:2014esa,Nishi:2015pta,Kobayashi:2015gga,Libanov:2016kfc,Kolevatov:2016ppi,Akama:2017jsa,Cai:2017dyi,Kolevatov:2017voe,Ye:2019sth,Mironov:2019qjt,Ilyas:2020qja,Zhu:2021whu,Zumalacarregui:2013pma, Gleyzes:2014dya, Langlois:2015cwa, Mironov:2020pqh}. Establishing which of these descriptions is consistent with the actual evolutionary history of our Universe requires observables \cite{Planck:2018jri,Planck:2019NonGaussianity,BICEPKeck:2021} capable of discriminating between competing mechanisms, rather than merely demonstrating that a given model can reproduce a particular spectral feature \cite{GarrigaMukhanov1999,Maldacena:2003,CreminelliZaldarriaga:2004,AssassiBaumannGreen:2012,SuyamaYamaguchi:2008,CheungEtAl:2008,Kobayashi:2011nu,KobayashiYamaguchiYokoyama:2011NG,DeFeliceTsujikawa:2011NG,DeFeliceTsujikawa:2013Shapes,GaoEtAl:2011TensorNG,Battarra:2014tga,GaoEtAl:2013Bispectra,Kobayashi:2016xpl,Ageeva:2026pld}. This distinction is especially important when different background solutions generate similar two-point spectra. Expansion--contraction dualities provide explicit examples of such nonuniqueness in cosmological perturbation theory \cite{Wands:1999}. An important task in this context is to develop complementary criteria that restrict the class of admissible cosmological histories and identify which additional observations can distinguish models that remain degenerate within a single observational channel.

Quantum fields offer one possible means of constructing such criteria. Their response to a time-dependent geometry is determined by their masses and spins, their couplings to spacetime curvature, and the dynamics of the corresponding degrees of freedom \cite{KolbLong:2024}. Consequently, one and the same cosmological history can leave distinct spectral signatures in the scalar and tensor sectors, in the entropy perturbation sector, and in the spectra of spectator fields \cite{GordonEtAl:2001,ChenWang:2010}.

The idea of using quantum fields as physical probes of the early Universe has been substantially developed within the cosmological collider program, which aims to extract information about the particle spectrum and particle interactions from the structure of primordial cosmological correlation functions \cite{Arkani-Hamed:2015bza}. A closely related approach in terms of its physical motivation is that of primordial standard clocks, in which characteristic oscillatory signatures of massive fields are regarded as a source of information about the time dependence of the scale factor, making it possible to distinguish inflationary scenarios from alternative cosmological scenarios \cite{ChenNamjooWang:2016,ChenLoebXianyu:2019,QuintinChenEbadi:2024}.

In the present work, we develop a complementary approach in which the object of spectroscopic investigation is the geometric history of spacetime itself. The central idea is to use the combined quantum responses of different fields and perturbation sectors to constrain the cosmological dynamics that generated them. Requiring these responses to be consistent with a common background geometry can potentially impose substantially stronger restrictions on the space of admissible cosmological histories than an analysis of each spectrum separately. We shall refer to this research program as \textit{cosmological spectroscopy}.

The physical mechanism underlying this approach is cosmological particle production. Modes that are positive-frequency in an initial stationary regime need not remain positive-frequency with respect to the mode basis defined at late times. The corresponding Bogoliubov transformation encodes information about the excitation of the initial vacuum and the correlations in the resulting quantum state \cite{Bogoliubov1947,Parker:1969au,BirrellDavies,Fulling,Ford:2021}. Graviton production, in particular, can arise both from the evolution of the homogeneous background \cite{Grishchuk1975,FordParker1977,Starobinsky1979,RubakovEtAl1982} and from the presence of scalar metric perturbations \cite{Mierna:2025vlm}. The resulting spectrum naturally leads to an inverse problem: which properties of the cosmological history can be reconstructed from the quantum excitations it generates?

\paragraph{Main results of the paper.}
In the tensor sector of general relativity, we explicitly
construct \textit{continuous families of distinct, regular
cosmological histories with identical particle-production
spectra} at all wavenumbers. The reconstruction ambiguity
thus extends beyond the previously established discrete
duality $a(\eta)\leftrightarrow a^{-1}(\eta)$
\cite{SchmidtFloerchinger:2026}.
Despite this degeneracy, the particle-production spectrum
determines certain integral characteristics of the geometry
exactly. One of the corresponding geometric sum rules leads
to our principal quantitative result.
Consider a scale factor that contracts from $a_i$ to
$a_{\min}>0$ and subsequently re-expands to $a_i$ over
a conformal time interval $[0,T]$, remaining constant
outside it. Denoting the logarithmic contraction depth
by $A=\ln(a_i/a_{\min})>0$, we obtain, for each tensor
polarization,
\begin{align}
    \mathcal M_{2,h}
    \equiv
    \int_0^\infty dk\,k^2\ln(1+n_{h,k})
    =
    \frac{\pi}{8}\int_0^T d\eta\,
    \left(\frac{a''}{a}\right)^2
    \geq
    \frac{2\pi}{T^3}\left(12A^2+A^4\right).
\end{align}
Thus, \textit{at fixed contraction depth and duration,
no choice of the scale-factor profile can make graviton
production arbitrarily small}.
We further characterize the sharp lower bound on
$\mathcal M_{2,h}$ through a variational principle and
establish a lower bound on the number density of produced
gravitons and an upper bound on the tensor
vacuum-persistence probability.

\paragraph{The inverse scattering formulation.}
From a mathematical perspective, the reconstruction problem posed above belongs to the broad class of inverse spectral problems in mathematical physics, in which the aim is to reconstruct a differential operator from its known spectral characteristics or to establish constraints on its structure \cite{Borg:1946,GelfandLevitan:1951,Marchenko:1952,Faddeev:1964,DeiftTrubowitz:1979,Simon:1999}. In our case, this formulation arises naturally: after passing to canonically normalized variables, the mode equations for cosmological perturbations can in many cases be cast in the form of a one-dimensional stationary Schrоdinger equation.

This correspondence between cosmological perturbation equations and the Schrоdinger spectral problem underlies a number of approaches to investigating the dynamics of the early Universe. In particular, inverse-scattering methods have been employed to reconstruct inflationary dynamics from primordial scalar and tensor spectra \cite{Mastache:2017,MastacheHurtado:2026}. This correspondence has also been developed theoretically and experimentally in analogue cosmology, including studies of particle production in systems based on Bose--Einstein condensates \cite{Viermann:2022,Sparn:2024,Schmidt:2024zpg}.

Despite their common mathematical structure, the corresponding physical formulations can differ substantially in their choice of observables, asymptotic conditions, and interpretation of spectral data. In the present work, we restrict our attention to a spatially flat Friedmann--Lemaître--Robertson--Walker (FLRW) spacetime with a regular positive scale factor that approaches nonzero constants in the asymptotic past and future. Under suitable decay conditions on the effective potentials, this setting allows one to define the in- and out-vacua unambiguously and to formulate a standard scattering problem on the full real line.

For the class of cosmological histories considered here, complete complex scattering data in the absence of bound states allow one to reconstruct the effective potential uniquely and, in the case of a massless minimally coupled field, the scale factor itself up to an overall normalization \cite{SchmidtFloerchinger:2026}. The particle-production spectrum, however, contains only part of the information encoded in the complex scattering data. In particular, it determines the reflection probability but does not directly determine the phase of the reflection amplitude $r_X(k)$. Henceforth, we shall refer to such spectral data as phase-blind.

Thus, the inverse problem of cosmological spectroscopy, in the formulation most natural for our purposes, is underdetermined even in the idealized case in which the particle-production spectrum is known for all wavenumbers. This raises a fundamental question concerning the mathematical structure of this nonuniqueness: how can distinct effective potentials characterized by identical reflection probabilities be related to one another, and which properties of these potentials remain invariant under the corresponding transformations?

The answer to this question turns out to be closely connected with the theory of nonlinear integrable systems. Of particular importance is the Korteweg--de Vries (KdV) equation \cite{KortewegDeVries:1895}. The associated integrable hierarchy and its generalizations have found applications in the study of boundary dynamics in three-dimensional gravity \cite{PerezTempoTroncoso:2016,FuentealbaEtAl:2018,GonzalezEtAl:2018,OjedaPerez:2019,Adami:2025pfk,Adami:2026jmo,Adami:2026ijw} and in black hole perturbation theory \cite{LenziSopuerta:2021,JaramilloLenziSopuerta:2024}.
The relevance of the KdV equation to the present problem stems from the intimate connection between its integrable structure and the spectral theory of the one-dimensional Schr\"odinger operator \cite{GardnerGreeneKruskalMiura:1967,Lax:1968}. An operator of precisely this form also governs the evolution of canonically normalized cosmological perturbations.

The connection between these two seemingly unrelated physical problems is not limited to the formal coincidence of the corresponding differential operators. The theory of the Korteweg--de Vries equation provides a systematic framework for studying deformations of the potential that preserve the spectrum of the Schrоdinger operator and certain properties of its scattering data. It also makes it possible to construct an infinite hierarchy of integral invariants expressed in terms of these data.
These properties are of particular interest to us because they make it possible both to investigate the nonuniqueness of cosmological reconstruction and to establish exact constraints on the geometry even when the available spectral information is incomplete.
With this in mind, before proceeding directly to the development of cosmological spectroscopy, we shall review the basic elements of the theory of the Korteweg--de Vries equation and its connection with the inverse spectral problem for the Schrоdinger operator.

\paragraph{The KdV equation and infinitely many cosmological histories.}
The KdV equation originally arose in the description of long, weakly nonlinear waves propagating in a dispersive medium:
\begin{align}
    \frac{\partial V}{\partial s}
    -6V\frac{\partial V}{\partial y}
    +\frac{\partial^3 V}{\partial y^3}=0,
    \label{eq:KdV}
\end{align}
where $V=V(y,s)$ is a real-valued function of two independent variables, the spatial coordinate $y$ and the evolution parameter $s$. The interplay between nonlinearity and dispersion allows for the existence of special localized solutions that propagate without changing their shape --- \textit{solitons}. The KdV equation also admits multisoliton solutions characterized by the preservation of the individual shapes and velocities of the solitons after their interaction, whose only effect is to produce the corresponding phase shifts.

How does the KdV equation \eqref{eq:KdV}, originally
introduced in hydrodynamics, emerge in the context of
cosmological particle production, and what can this
connection reveal about the reconstruction of
cosmological histories from spectral data?

To answer this question, let us turn directly to the spectral structure of our problem. As will be shown in the main body of this work, and as mentioned above, the description of the evolution of cosmological perturbations naturally leads to a spectral problem for the one-dimensional Schrоdinger operator
\begin{align}
    L(y,0)=-\partial_y^2+V(y,0),
    \qquad
    L(y,0)\psi_k=k^2\psi_k, \nonumber
\end{align}
where the effective potential $V(y,0)$ encodes information about the cosmological history under consideration.
Let us introduce a one-parameter family of unitary operators $U(s)$ and define a family of spectral operators
\begin{align}
    L(y,s)=U(s)L(y,0)U^\dagger(s).
    \label{eq:unitary_Lax_evolution}
\end{align}
By virtue of the unitarity of this transformation, the operators $L(y,s)$ and $L(y,0)$ have identical spectra. In particular, if $\psi_k(y,0)$ is an eigenfunction of the operator $L(y,0)$ corresponding to the spectral parameter $k^2$, then the function
\begin{align}
    \psi_k(y,s)=U(s)\psi_k(y,0)\nonumber
\end{align}
is an eigenfunction of the operator $L(y,s)$. Thus, the auxiliary evolution changes the eigenfunctions of the spectral operator while leaving the corresponding spectral values unchanged.

Differentiating Eq.~\eqref{eq:unitary_Lax_evolution} with respect to the parameter $s$ and introducing the evolution generator $B(s)$, we obtain
\begin{align}
    \frac{\partial L}{\partial s}
    =
    \left[
        B,
        L
    \right], \qquad     B(s)=
    \left(\frac{\partial U}{\partial s}\right)U^{-1}. \nonumber
\end{align}
This equation is known as the Lax equation \cite{Lax:1968}, and the corresponding pair of operators $(L,B)$ is called a Lax pair. Moreover, the unitarity of the operator $U(s)$ implies that the generator $B$ is anti-Hermitian and hence that the operator ${H}_{\mathrm{aux}}=-iB$ is Hermitian. The Lax equation can therefore be rewritten in the familiar form of the Heisenberg equation of quantum mechanics:
\begin{align}
    \frac{\partial L}{\partial s}
    =
    i[{H}_{\mathrm{aux}},L]. \nonumber
\end{align}
In this sense, the operator ${H}_{\mathrm{aux}}=-iB$ can be interpreted as an auxiliary Hamiltonian generating the evolution of the spectral operator $L(y,s)$ in the space of isospectral operators.

Consider the simplest nontrivial third-order generator $B$ that preserves the differential structure of the original one-dimensional Schrоdinger operator $L(y,0)$,
\begin{align}
    B=-4\partial_y^3+6V\partial_y+3\partial_yV.
    \label{eq:KdV_Lax_generator}
\end{align}
By directly evaluating the commutator of $L(y,s)=-\partial_y^2+V(y,s)$ and the operator in Eq.~\eqref{eq:KdV_Lax_generator}, we obtain
\begin{align}
    [B,L]=6V\partial_y V-\partial_y^3V=\partial_s L, \nonumber
\end{align}
a form of the Lax equation in which we immediately recognize the Korteweg--de Vries equation \eqref{eq:KdV}.

We thus arrive at a remarkable result: the KdV equation \eqref{eq:KdV} defines a special isospectral evolution of the one-dimensional Schrоdinger operator $L(y,s)$ that preserves not only its spectrum but also the differential structure of the operator itself. In other words, by solving the Cauchy problem for the KdV equation with the initial condition $V(y,0)=V_0(y)$, we construct a continuous family of potentials $V(y,s)$ for which the corresponding Schrоdinger operators are unitarily equivalent to the original operator $L(y,0)$. The parameter $s$ then specifies the position of the potential along the orbit of the isospectral flow.

Let us now use the tensor sector of general relativity to demonstrate the existence of a continuous family of regular cosmological histories characterized by identical particle-production spectra.

Consider an initial cosmological history described by a regular positive scale factor $a(\eta,0)$ satisfying the asymptotic conditions
\begin{align}
    a(\eta,0)>0,
    \qquad
    a(\eta,0)=a_{\text{as},\pm}>0,\qquad \eta\to\pm\infty. \nonumber
\end{align}
As will be shown in the main body of this work, the corresponding effective potential in the tensor sector takes the form
\begin{align}
    V_{h}(\eta,0)
    =
    \mathcal H'(\eta,0)+\mathcal H^2(\eta,0),
    \label{eq:KdV_initial_tensor_potential}
\end{align}
where $\mathcal H(\eta,0)$ is the undeformed conformal Hubble parameter.

Note that Eq.~\eqref{eq:KdV_initial_tensor_potential} has precisely the structure of the Miura transformation \cite{Miura:1968}, which relates solutions of the Korteweg--de Vries equation to those of its modified counterpart. This allows us to extend the isospectral evolution of the effective potential directly to the cosmological geometry in a natural way.

Consider the Cauchy problem for the modified Korteweg--de Vries (mKdV) equation:
\begin{align}
    \frac{\partial\mathcal H}{\partial s}
    -6\mathcal H^2
    \frac{\partial\mathcal H}{\partial\eta}
    +\frac{\partial^3\mathcal H}{\partial\eta^3}
    =0,
    \qquad
    \mathcal H(\eta,0)=\mathcal H_0(\eta).
    \label{eq:cosmological_mKdV}
\end{align}
Using the Miura transformation, we define a family of effective potentials as in Eq.~\eqref{eq:KdV_initial_tensor_potential} and obtain
\begin{align}
    &\frac{\partial V_h}{\partial s}
    -6V_h\frac{\partial V_h}{\partial\eta}
    +\frac{\partial^3V_h}{\partial\eta^3}=
    \left(\frac{\partial}{\partial\eta}
    +2\mathcal H\right)
    \left(
        \frac{\partial\mathcal H}{\partial s}
        -6\mathcal H^2
        \frac{\partial\mathcal H}{\partial\eta}
        +\frac{\partial^3\mathcal H}{\partial\eta^3}
    \right)=0. \nonumber
\end{align}
Thus, the evolution of the conformal Hubble parameter along the mKdV flow induces the evolution of the corresponding effective potential along the KdV flow.

Let us now reconstruct the scale factor corresponding to each value of the auxiliary parameter $s$. From the definition of the conformal Hubble parameter, we have
\begin{align}
        a(\eta,s)
        =
        a_{\text{as},-}\exp\left(
            \int_{-\infty}^{\eta}
            du\,\mathcal H(u,s)
        \right).
    \label{eq:KdV_scale_factor_family}
\end{align}
Clearly, at $s=0$, this expression reproduces the initial cosmological history, $a(\eta,0)=a_0(\eta).$

By directly differentiating Eq.~\eqref{eq:KdV_scale_factor_family}, we verify that the cosmological history thus constructed indeed reproduces the effective potential,
\begin{align}
    \frac{\partial_\eta^2a(\eta,s)}{a(\eta,s)}
    =
    \partial_\eta\mathcal H(\eta,s)
    +\mathcal H^2(\eta,s)
    =
    V_h(\eta,s). \nonumber
\end{align}
Of particular interest is the question of whether the asymptotic properties of the original cosmological history are preserved. Let us rewrite the mKdV equation \eqref{eq:cosmological_mKdV} in the form of a local conservation law:
\begin{align}
    \frac{\partial\mathcal H}{\partial s}
    =
    \frac{\partial}{\partial\eta}
    \left(
        2\mathcal H^3
        -\frac{\partial^2\mathcal H}{\partial\eta^2}
    \right). \nonumber
\end{align}
Integrating this equation over the full real line gives
\begin{align}
    \frac{d}{ds}
    \int_{-\infty}^{+\infty}
    d\eta\,\mathcal H(\eta,s)
    =
    \left[
        2\mathcal H^3
        -\partial_\eta^2\mathcal H
    \right]_{-\infty}^{+\infty}
    =0, \nonumber
\end{align}
where we have assumed sufficiently rapid decay of $\mathcal H$ and its derivatives at infinity. Consequently, the quantity
\begin{align}
    \mathcal{C}[\mathcal H]
    =
    \int_{-\infty}^{+\infty}
    d\eta\,\mathcal H(\eta,s) \nonumber
\end{align}
is an integral of motion of the mKdV flow.

From a geometric perspective, this integral of motion admits a direct interpretation:
\begin{align}\label{eq:KdV_asymptotic_scale_invariance}
    \mathcal{C}[\mathcal H]
    &=
    \int_{-\infty}^{+\infty}
    d\eta\,\partial_\eta\ln a(\eta,s)=
    \ln\frac{a(+\infty,s)}{a(-\infty,s)}\to    \frac{a(+\infty,s)}{a(-\infty,s)}
        =
        \frac{a_+}{a_-}
        =
        \mathrm{const}.
\end{align}
Since the normalization of the scale factor in the asymptotic past has been fixed, Eq.~\eqref{eq:KdV_asymptotic_scale_invariance} implies that both asymptotic values of the scale factor are preserved. Thus, mKdV flows preserve the class of regular, asymptotically static cosmological backgrounds considered here.

Let us now turn to the spectral properties of the family of cosmological histories thus constructed. Since the corresponding effective potentials satisfy the KdV equation, the operators $L_h(s)$ are related by the isospectral Lax evolution \eqref{eq:unitary_Lax_evolution}. Furthermore, as follows from the evolution law for scattering data along the KdV flow discussed above, the transmission and reflection amplitudes $t$ and $r$ satisfy
\begin{align}
    t_h(k,s)=t_h(k,0),
 \qquad
    r_h(k,s)=r_h(k,0)\exp(8ik^3s),
    \label{eq:KdV_cosmological_reflection_evolution}
\end{align}
where we adopt the convention of incidence from the right.

Consequently, the reflection and transmission probabilities are independent of the auxiliary parameter $s$. Using the relation between the occupation numbers of the tensor modes and the scattering data,
\begin{align}
    n_{h,k}(s)
    =
    |\beta_{h,k}(s)|^2
    =
    \frac{|r_h(k,s)|^2}{|t_h(k,s)|^2}, \nonumber
\end{align}
we finally obtain
\begin{align}
        n_{h,k}(s)=n_{h,k}(0),
        \qquad \forall k>0. \nonumber
\end{align}
Thus, \textit{we have explicitly constructed a family of regular, asymptotically static cosmological histories related by the mKdV flow and characterized by exactly identical spectra of tensor particle production}.
In particular, for a nontrivial reflection spectrum, the evolution of the phase of the reflection amplitude according to Eq.~\eqref{eq:KdV_cosmological_reflection_evolution} ensures that the corresponding effective potentials, and hence the cosmological histories that generate them, are distinct.
This result shows that the nonuniqueness of the inverse problem of cosmological spectroscopy is not exhausted by the previously considered discrete duality \cite{SchmidtFloerchinger:2026}
\begin{align*}
    a(\eta)\longleftrightarrow a^{-1}(\eta).
\end{align*}
On the contrary, the theory of integrable systems establishes the existence of continuous families of spectrally indistinguishable cosmological histories.

\paragraph{Integration of the KdV equation by the inverse scattering method.}
The Lax representation discussed above not only establishes the existence of an isospectral evolution but also provides a method for the exact integration of the KdV equation. This approach, proposed in Refs. \cite{GardnerGreeneKruskalMiura:1967,GardnerGreeneKruskalMiura:1974}, is based on classical results in inverse spectral theory \cite{GelfandLevitan:1951,Marchenko:1952,Faddeev:1964}. It may be regarded as a nonlinear analogue of the Fourier transform: rather than solving the nonlinear equation for the potential directly, one passes to the scattering data, whose evolution turns out to be linear.

Indeed, for a real, rapidly decaying potential, one introduces the Jost solutions $f_\pm(y,k,s)$ of the operator $L(y,s)$, normalised by the conditions $f_\pm(y,k,s)\sim e^{\pm iky}$ as $y\to\pm\infty$. Adopting the convention of incidence from the right, we have, as $y\to+\infty$ and for $k>0$,
\begin{align}
    f_-(y,k,s)\sim A(k,s)e^{-iky}+C(k,s)e^{iky},
    \qquad t=\frac{1}{A},\qquad r=\frac{C}{A}. \nonumber
\end{align}
It follows from the Lax representation and the asymptotic behaviour of the generator $B\to-4\partial_y^3$ that the Jost solutions with fixed normalisation satisfy the equations
\[
\partial_s f_\pm=(B\mp4ik^3)f_\pm.
\]
Matching the coefficients of the plane waves, we obtain $\partial_s A=0$ and $\partial_s C=8ik^3 C$, which yields the result previously used for the transmission and reflection amplitudes:
\begin{align}
    t(k,s)=t(k,0),\qquad r(k,s)=r(k,0)e^{8ik^3s}. \nonumber
\end{align}
If the operator admits bound states with eigenvalues $-\kappa_j^2$, the complete right scattering data take the form
\[
\mathcal S(s)=\{r(k,s),\{\kappa_j,c_j(s)\}_{j=1}^N\},\qquad c_j=\|f_+(\cdot,i\kappa_j,s)\|_{L^2}^{-2}.
\]
Along the KdV flow, the quantities $\kappa_j$ are conserved, while $c_j(s)=c_j(0)e^{8\kappa_j^3s}$.

To reconstruct the potential from the data $\mathcal S(s)$, we employ the Marchenko--Faddeev method \cite{Marchenko:1952,Faddeev:1964,DeiftTrubowitz:1979,Marchenko:2011}. Let us introduce the function
\begin{align}
    F(z;s)=\frac{1}{2\pi}\int_{-\infty}^{+\infty}dk\,r(k,s)e^{ikz}
    +\sum_{j=1}^{N}c_j(s)e^{-\kappa_j z}, \nonumber
\end{align}
where the first and second terms are determined by the continuous and discrete parts of the scattering data, respectively. The kernel $K(y,z;s)$ of the transformation operator relating the free solution to the right Jost solution is determined by the relations
\begin{align}
    f_+(y,k,s)&=e^{iky}+\int_y^\infty dz\,K(y,z;s)e^{ikz}, \nonumber\\
    K(y,z;s)&+F(y+z;s)+\int_y^\infty du\,K(y,u;s)F(u+z;s)=0,
    \qquad z\geq y, \nonumber
    \\
    V(y,s)&=-2\frac{d}{dy}K(y,y;s). \nonumber
\end{align}
Thus, given admissible scattering data, the reconstruction of the potential reduces to solving the linear Marchenko integral equation.

This method is closely related to the Gel'fand--Levitan method \cite{GelfandLevitan:1951}. In its classical formulation on the half-line, the input data consist of the spectral measure of the Sturm--Liouville operator, and the transformation operator is constructed in terms of solutions normalised at a finite endpoint; the corresponding integral equation involves integration over the interval $[0,y]$. In the Marchenko formulation on the full real line considered above, asymptotically normalised Jost solutions and the scattering data themselves are used, and integration is performed over $[y,+\infty)$. Thus, both methods share a common structure based on the reconstruction of the potential through the kernel of a transformation operator, but differ in the choice of spectral data and the normalisation of the solutions. The Marchenko--Faddeev formalism is therefore the most natural one for the cosmological problem considered here.

\paragraph{The integrable structure of KdV, the Virasoro algebra, and trace identities.}
One of the properties of the KdV equation most relevant to our problem is its Hamiltonian integrability \cite{ZakharovFaddeev:1971,Magri:1978}. The equation admits two compatible Hamiltonian structures defined by the differential Poisson operators
\begin{align}
    \mathcal J_1=\partial_y,\qquad
    \mathcal J_2=-\partial_y^3+4V\partial_y+2\partial_yV, \nonumber
\end{align}
For functionals $F[V]$ and $G[V]$, the corresponding brackets are defined as
\[
\{F,G\}_a=\int dy\Big(\frac{\delta F}{\delta V}\Big)\mathcal J_a\Big(\frac{\delta G}{\delta V}\Big),\qquad a=1,2.
\]
In particular, the same KdV flow can be expressed in two Hamiltonian forms:
\begin{align}
    \partial_s V=\mathcal J_1\frac{\delta H_2}{\delta V}
    =\mathcal J_2\frac{\delta H_1}{\delta V},
    \qquad
   H_1=\frac12\int dy\,V^2,\qquad
   H_2=\int dy\,\left[V^3+\frac12 (\partial_yV)^2\right]. \nonumber
\end{align}
The compatibility of the two Poisson brackets makes it possible, through the Lenard--Magri recursion, to construct a hierarchy of commuting Hamiltonian flows and integrals of motion in involution. Up to normalisation factors, the first few of these integrals are given by
\begin{align}
    I_1[V]=\int_{\mathbb R}dy\,V,\qquad
    I_3[V]=\int_{\mathbb R}dy\,V^2,\qquad
    I_5[V]=\int_{\mathbb R}dy\,\left(V_y^2+2V^3\right). \nonumber
\end{align}
This construction constitutes an infinite-dimensional analogue of Liouville integrability.

Of particular interest is the algebraic nature of the second Hamiltonian structure \cite{GelfandDikii:1975,BazhanovLukyanovZamolodchikov:1996}. Indeed, consider the functional
\[
G_\epsilon[V]=\frac12\int dy\,\epsilon(y)V(y),
\]
where $\epsilon$ is a smooth test function. The transformation it generates with respect to the second bracket takes the form
\begin{align}
    \delta_\epsilon V=\{V,G_\epsilon\}_2
    =\epsilon \partial_yV+2(\partial_y\epsilon) V-\frac12\partial_y^3\epsilon.
    \label{eq:intro_KdV_Virasoro}
\end{align}
In the periodic setting, this structure realises the classical Virasoro algebra in the space of Fourier modes. The last term in \eqref{eq:intro_KdV_Virasoro} corresponds to the central term and is related to the Schwarzian derivative arising under finite coordinate transformations. It is precisely this structure that characterises the infinitesimal conformal transformation of a chiral component of the energy--momentum tensor in two-dimensional conformal field theory. This connection was developed at the quantum level in the work  \cite{BazhanovLukyanovZamolodchikov:1996}, where a family of mutually commuting quantum integrals of motion was constructed whose classical limit is related to the KdV Hamiltonians.

Thus, the integrability of KdV makes it possible to identify an infinite set of local integral characteristics of the potential that are conserved along its isospectral evolution. Of fundamental importance for our purposes, however, is the fact that \textit{these quantities can be expressed directly in terms of the scattering data}. This connection is established by the classical trace identities \cite{BuslaevFaddeev:1960,Faddeev:1964,DeiftTrubowitz:1979}: the coefficients of the high-energy expansion of the logarithm of the inverse transmission amplitude are determined by local differential polynomials in the potential and, through the analytic properties of the transmission amplitude, can be expressed in terms of integrals over the scattering data and contributions from bound states. An analogous structure has already been exploited in the reconstruction of black hole greybody factors from the KdV integrals associated with the effective scattering potential \cite{LenziSopuerta:2023a,LenziSopuerta:2023b,AlbercaLenziSopuerta:2026}.

In our formulation, the relation between the Bogoliubov coefficients and the scattering data yields the equality $\ln(1+n_{X,k})=-\ln|t_X(k)|^2$. The natural spectral quantities are therefore the logarithmic moments
\begin{align}
    \mathcal M_{2m,X}=\int_0^\infty dk\,k^{2m}\ln(1+n_{X,k}),
    \qquad m=0,1,2,\ldots . \nonumber
\end{align}
In the absence of bound states and for sufficiently regular potentials, the first three trace identities take a particularly simple form:
\begin{align}
    \mathcal M_{0,X}=\frac{\pi}{2}I_1[V_X],\qquad
    \mathcal M_{2,X}=\frac{\pi}{8}I_3[V_X],\qquad
    \mathcal M_{4,X}=\frac{\pi}{32}I_5[V_X]. \nonumber
\end{align}
The KdV integrals of motion thereby acquire a direct geometrical interpretation: in particular, in the tensor sector of general relativity, as will be shown in detail in the main body of this work, the second moment determines the positive functional
\[
\int d\eta\,[(\mathcal H')^2+\mathcal H^4].
\]
Thus, despite the non-uniqueness of the reconstruction of the geometrical history itself, we can extract exact integral constraints on it from particle production spectra without having to reconstruct the phase of the reflection amplitude. For the finite contraction and re-expansion considered above, minimizing precisely this geometric functional at fixed contraction depth and conformal duration yields the sharp lower bound on the integrated tensor response derived in Section~\ref{sec:cost}.

This paper is organized as follows. In Section~\ref{sec:scattering}, we formulate the scalar and tensor perturbation equations as auxiliary one-dimensional scattering problems, relate the Bogoliubov coefficients to scattering amplitudes, and discuss the phase ambiguity of the inverse problem. Section~\ref{sec:trace} establishes the phase-blind
geometric sum rules and discusses their interpretation
in terms of cosmological particle production and the
in--out effective action. In Section~\ref{sec:cost}, we establish lower bounds on the integrated tensor response for a finite contraction followed by re-expansion and characterize the sharp variational bound. Section~\ref{sec:explicit_bounce_checks} illustrates these results using two explicit bouncing backgrounds. In Section~\ref{sec:summary}, we summarize our findings
and outline directions for further investigation.

\section{Cosmological particle production as a scattering problem}
\label{sec:scattering}

\subsection{Schrоdinger equations for scalar and tensor perturbations}
\label{sec:cosmological_mode_equations}

We consider a cosmological gravity--matter system with one propagating
scalar curvature perturbation $\zeta$ and two tensor helicities
$h_\lambda$, $\lambda=\pm2$. Each sector evolves on the same
background. The quadratic action in each sector determines how the corresponding perturbations respond to the evolution of the background geometry and matter fields.

We consider a spatially flat FLRW spacetime,
\begin{align}
    ds^2
    &=
    a^2(\eta)
    \left(
        -d\eta^2+d\mathbf{x}^2
    \right),
    &
    dt&=a(\eta)\,d\eta,
    &
    a(\eta)&>0, \nonumber
\end{align}
where $\eta$ and $t$ denote conformal and cosmic time,
respectively. After the nondynamical lapse and shift perturbations
have been eliminated \cite{Maldacena:2003,Kobayashi:2011nu}, we assume that the propagating scalar
perturbation $\zeta$ and each tensor polarization $h_\lambda$ admit
quadratic actions of the form
\begin{subequations}

\begin{align}
    S_\zeta^{(2)}
    &=
    \frac12
    \int d\eta\,d^3x\,a^2(\eta)
    \left[
        \mathcal G_\zeta(\eta)(\zeta')^2
        -
        \mathcal F_\zeta(\eta)(\nabla\zeta)^2
    \right], \nonumber
    \\
    S_h^{(2)}
    &=
    \frac12
    \sum_{\lambda=\pm 2}
    \int d\eta\,d^3x\,a^2(\eta)
    \left[
        \mathcal G_h(\eta)|h_\lambda'|^2
        -
        \mathcal F_h(\eta)|\nabla h_\lambda|^2
    \right],
    \label{eq:tensor_quadratic_action}
\end{align}
\end{subequations}
where a prime denotes a derivative with respect to conformal time \(\eta\), unless otherwise specified.
The fixed normalization of the tensor polarizations is absorbed
into $\mathcal G_h$ and $\mathcal F_h$. On a homogeneous,
isotropic, and parity-symmetric background with parity-invariant dynamics, the two tensor
polarizations obey the same linear equation. We quote tensor
quantities per polarization. When summing independent degrees of
freedom we use $g_\zeta=1$ and $g_h=2$.

Let $X\in\{\zeta,h\}$ label the sector and let $u_X$ denote one
perturbation, with $u_\zeta=\zeta$ and $u_h=h_\lambda$
at fixed $\lambda$. The quadratic action per degree of freedom is then
\begin{align}
    S_{X,1}^{(2)}
    =
    \frac12\int d\eta\,d^3x\,a^2
    \left[
        \mathcal G_X |u_X'|^2
        -\mathcal F_X |\nabla u_X|^2
    \right].
    \label{eq:channel_action}
\end{align}
The full tensor action in \eqref{eq:tensor_quadratic_action} is the
sum of these single-polarization actions.

Actions of the form \eqref{eq:channel_action} arise in Einstein gravity and in broad
classes of scalar--tensor theories, see Ref.
\cite{Kobayashi:2019hrl} for a review.
The functions $\mathcal G_X$ and $\mathcal F_X$ are determined
by the background solution and the underlying Lagrangian. We
assume $\mathcal G_X(\eta)>0,\;
    \mathcal F_X(\eta)>0$
throughout the evolution. The first condition gives a positive
quadratic kinetic term, while the second gives a real propagation
speed. These conditions are necessary for the perturbative
description used below, although a complete physical model must
also remain weakly coupled on the relevant scales \cite{Koehn:2015vvy,deRham:2017aoj,Baumann:2011dt,Joyce:2011kh,Ageeva:2018lko,Ageeva:2020gti,Ageeva:2020buc,Ageeva:2021StrongGravity,Ageeva:2022fyq,Ageeva:2022asq,Ageeva:2024vtr,GilChoi:2025hbs}.

We introduce the propagation sound speed, the conformal-time canonical
normalization function, and the corresponding canonical variable,
\begin{align}
    c_X
    &=
    \sqrt{\frac{\mathcal F_X}{\mathcal G_X}},
    &
    z_X
    &=
    a\sqrt{\mathcal G_X},
    &
    v_X
    &=
    z_X u_X. \nonumber
\end{align}
Variation of the action \eqref{eq:channel_action} gives
\begin{align}
    \left(z_X^2u_X'\right)'
    -
    z_X^2c_X^2\nabla^2u_X
    =
    0. \nonumber
\end{align}
Using the spatial Fourier decomposition
\begin{align}
    u_X(\eta,\mathbf{x})
    =
    \int
    \frac{d^3k}{(2\pi)^{3/2}}\,
    u_{X,\mathbf{k}}(\eta)e^{i\mathbf{k}\cdot\mathbf{x}},
    \qquad
    u_{X,-\mathbf{k}}=u_{X,\mathbf{k}}^*, \nonumber
\end{align}
where we also have 
$e_{ij}^{\lambda}(-\mathbf{k})=e_{ij}^{\lambda *}(\mathbf{k})$
for the polarization tensors. For a fixed $\mathbf{k}$ we write
$k=|\mathbf{k}|$ and suppress its direction in the mode equation,
\begin{align}
    \left(z_X^2u_{X,k}'\right)'
    +
    z_X^2c_X^2k^2u_{X,k}
    =
    0. \nonumber
\end{align}
The rescaled mode $v_{X,k}\equiv z_X u_{X,k}$ then satisfies
\begin{align}
    v_{X,k}''
    +
    \left[
        c_X^2(\eta)k^2
        -
        \frac{z_X''}{z_X}
    \right]
    v_{X,k}
    =
    0.
    \label{eq:mode_general}
\end{align}
This is the usual Mukhanov--Sasaki-type \cite{Mukhanov:1988jd,Sasaki:1986hm,GarrigaMukhanov1999} equation for a single
propagating perturbation sector. It can be interpreted as the
equation of a harmonic oscillator with a time-dependent frequency,
\begin{align}
    \omega_{X,k}^2(\eta)
    =
    c_X^2(\eta)k^2
    -
    \frac{z_X''}{z_X}. \nonumber
\end{align}
A nonadiabatic variation of this frequency mixes positive- and
negative-frequency modes and can therefore produce particles or,
equivalently, generate squeezing of the perturbation state.

When $c_X$ depends on time, Eq.~\eqref{eq:mode_general} doesn't  yet
have the standard stationary scattering form because the coefficient
of $k^2$ is time dependent. The propagation of perturbations in scalar--tensor theories can be understood in terms of an effective acoustic geometry, which generally differs from the spacetime geometry defined by the gravitational metric \cite{Sawicki:2024ryt}. We thus remove this dependence exactly by
introducing the acoustic time $y_X$ and the canonical normalization
function $q_X$,
\begin{align}
    dy_X
    &=
    c_X(\eta)\,d\eta,
    &
    q_X
    &=
    z_X\sqrt{c_X}
    =
    a\left(\mathcal G_X\mathcal F_X\right)^{1/4},
    &
    w_X
    &=
    q_X u_X
    =
    \sqrt{c_X}\,v_X. \nonumber
\end{align}
The quantity $q_X$ is sometimes called the \textit{pump function}. It is
not an additional dynamical field; it is a background-dependent
canonical normalization function whose evolution controls the
parametric amplification of the perturbation. This construction admits an effective-geometric
interpretation, analogous to that developed for
perturbations in $k$-essence theories
\cite{Babichev:2007dw}.
Indeed, the quadratic action \eqref{eq:channel_action}
has the form of the action of a massless minimally
coupled scalar field propagating in the effective
FLRW geometry
\begin{align}
    ds_{X,\mathrm{eff}}^2
    =
    q_X^2(y_X)
    \left(-dy_X^2+d\mathbf{x}^2\right).
    \nonumber
\end{align}
Thus, $q_X$ plays the role of an effective scale
factor for the corresponding perturbation sector.
In terms of $y_X$ and $w_X$, the quadratic action \eqref{eq:channel_action} becomes, up to
boundary terms,
\begin{align}
    S_{X,1}^{(2)}
    =
    \frac12
    \int dy_X\,d^3x
    \left[
        \left(\partial_{y_X}w_X\right)^2
        -
        (\nabla w_X)^2
        +
        V_X(y_X)w_X^2
    \right],
    \qquad
    V_X(y_X)
    =
    \frac{\partial_{y_X}^2q_X}{q_X}. \nonumber
\end{align}
The Fourier modes consequently satisfy
\begin{align}
    \frac{\partial^2w_{X,k}}{\partial y_X^2}
    +
    \left[
        k^2
        -
        \frac{\partial_{y_X}^2q_X}{q_X}
    \right]
    w_{X,k}
    =
    0,
    \label{eq:canonical_mode_equation}
\end{align}
or, equivalently,
\begin{align}
    \left[
        -\frac{\partial^2}{\partial y_X^2}
        +
        V_X(y_X)
    \right]
    w_{X,k}
    =
    k^2w_{X,k},
    \qquad
    V_X(y_X)
    =
    \frac{\partial_{y_X}^2q_X}{q_X}.
    \label{eq:schrodinger}
\end{align}
Equation~\eqref{eq:schrodinger} is mathematically identical to a
stationary one-dimensional Schrоdinger equation \cite{Garriga:1989jx,Habib:2004hd,Schmidt:2024zpg}.\footnote{This rewriting is exact within
linear perturbation theory. It doesn't  involve a nonrelativistic
limit, a slow-roll expansion, a WKB approximation, or an assumption
of weak particle production.} The acoustic
time $y_X$ plays the role of the auxiliary scattering coordinate,
and $k^2$ is the spectral parameter. Despite this mathematical correspondence, $w_{X,k}$
remains a relativistic cosmological mode function,
while $k^2$ plays the role of an energy eigenvalue
only in the auxiliary scattering problem.

For later use, it is convenient to introduce the logarithmic rate
of the canonical normalization function,
\begin{align}
    W_X(y_X)
    &=
    \partial_{y_X}\ln q_X
    =
    \frac{1}{c_X}
    \left[
        \mathcal H
        +
        \frac14
        \frac{d}{d\eta}
        \ln\left(\mathcal G_X\mathcal F_X\right)
    \right],
    &
    \mathcal H
    &=
    \frac{a'}{a}.
    \label{eq:logarithmic_pump_rate}
\end{align}
The potential then takes the Riccati form
\begin{align}
    V_X
    =
    \partial_{y_X}W_X+W_X^2.
    \label{eq:riccati_potential}
\end{align}
The corresponding auxiliary operator factorizes as
\begin{align}
    L_X
    &=
    -\partial_{y_X}^2+V_X
    =
    Q_X^\dagger Q_X,
    &
    Q_X
    &=
    \partial_{y_X}-W_X.
    \label{eq:channel_factorization}
\end{align}
Provided that $q_X$ is regular and strictly positive, 
the factorization of $L_X$ ensures that it is a 
nonnegative operator. Indeed, for any function $f$ 
in its self-adjoint domain, we have
\begin{align}
    \langle f,L_X f\rangle
    =
    \lVert Q_X f\rVert^2
    \geq 0.
    \label{eq:channel_operator_positivity}
\end{align}
Consequently, the auxiliary Schrоdinger operator 
$L_X$ admits no negative-energy bound states. \textit{The auxiliary operator
therefore has no negative-energy bound states}. This fact will be
important when the scattering trace identities are applied below,
because it removes the discrete negative-energy contributions from
the corresponding sum rules.

The scalar and tensor sectors probe different aspects of the background evolution, as can be seen from the structure of their respective potentials. In
Einstein gravity with a constant Planck mass and no tensor source,
the tensor coefficients are constant,
\begin{align}
    \mathcal G_h
    &=
    \mathcal F_h
    =
    \mathrm{const},
    &
    c_h&=1,
    &
    y_h&=\eta,
    &
    q_h&=C_h a,
    \label{eq:einstein_tensor_coefficients}
\end{align}
where $C_h\equiv \sqrt{\mathcal G_h}$ is fixed by the Planck mass and the
normalization convention for $h_\lambda$ and drops out of the potential.
Hence
\begin{align}
    W_h
    &=
    \mathcal H,
    &
    V_h
    &=
    \frac{a''}{a}
    =
    \mathcal H'+\mathcal H^2.
    \label{eq:einstein_tensor_channel}
\end{align}
The tensor scattering problem therefore probes the scale-factor
history directly.

The scalar canonical normalization function is instead
\begin{align}
    q_\zeta
    =
    a\left(\mathcal G_\zeta\mathcal F_\zeta\right)^{1/4},
    \label{eq:scalar_canonical_normalization}
\end{align}
and its logarithmic rate is
\begin{align}
    W_\zeta
    =
    \frac{1}{c_\zeta}
    \left[
        \mathcal H
        +
        \frac14
        \frac{d}{d\eta}
        \ln\left(\mathcal G_\zeta\mathcal F_\zeta\right)
    \right]. \nonumber
\end{align}
The scalar spectrum consequently probes not only the geometry but
also the time dependence of the kinetic and gradient coefficients
of the matter sector. The tensor and scalar channels therefore
encode different combinations of the same background quantities.
The precise sense in which their information is complementary will
be discussed after the corresponding scattering data have been
introduced.

Particular care is required in the scalar sector of 
bouncing cosmologies. The scalar perturbation variable 
must remain regular throughout the evolution, and the 
kinetic and gradient coefficients of its quadratic action 
must remain positive. Expressions for the scalar 
normalization that are well defined during expansion 
may become singular during the bounce, requiring a 
different choice of perturbation variable or gauge
\cite{AllenWands:2004,Battarra:2014tga,Ijjas:2018}.
Unlike in the Einstein tensor sector, the scale factor 
alone is therefore insufficient to determine the scalar 
mode equation. The functions $\mathcal G_\zeta$, 
$\mathcal F_\zeta$, and $c_\zeta$ must be derived from the 
underlying gravity--matter theory.

The underlying theory must also admit the background 
evolution itself. A canonical scalar field minimally 
coupled to Einstein gravity cannot support a spatially 
flat nonsingular bounce, since the background equations 
imply
$\dot H=-\dot{\bar\phi}^{\,2}/(2M_{\rm Pl}^2)\leq0$,
whereas a bounce requires an increase in $H$ from negative 
to positive values. More general scalar-field theories 
may also encounter obstructions to stable violation 
of the null energy condition \cite{Vikman:2005}.
Realizing a nonsingular bounce therefore requires 
additional matter interactions, such as those arising 
in theories with kinetic gravity braiding, or modified 
gravitational dynamics
\cite{DeffayetPujolasSawickiVikman:2010,EassonSawickiVikman:2011,Kobayashi:2016xpl}.

Finally, in order to define unambiguous in- and out-particle states
and to apply the standard full-line scattering trace identities,
we assume asymptotically stationary regimes,
\begin{align}
    a(\eta)
    &\to
    a_{\mathrm{as},\pm}>0,
    &
    c_X(\eta)
    &\to
    c_{X,\pm}>0,
    &
    q_X(\eta)
    &\to
    q_{X,\pm}>0,
    \qquad
    \eta\to\pm\infty. \nonumber
\end{align}
Since $dy_X=c_X\,d\eta$ with $c_{X,\pm}>0$, acoustic time covers the
full real line. We further assume that $\partial_{y_X}q_X$ and
$\partial_{y_X}^2q_X$ tend to zero at both ends. It then follows that
\begin{align}
    W_X(y_X)\to0,
    \qquad
    V_X(y_X)\to0,
    \qquad
    y_X\to\pm\infty. \nonumber
\end{align}
We take the potentials to be real and
sufficiently short ranged, for example
\begin{align}
    \int_{-\infty}^{\infty}
    dy_X\,
    \left(1+|y_X|\right)
    |V_X(y_X)|
    <
    \infty,
    \label{eq:channel_short_range}
\end{align}
together with the additional regularity required for the spectral
moments used below. Under these assumptions, both channels define
standard one-dimensional scattering problems with well-defined
positive-frequency in- and out-modes.

\subsection{Bogoliubov transformations and cosmological particle production}

For each sector $X\in\{\zeta,h\}$, the short-range condition
\eqref{eq:channel_short_range} on $V_X(y_X)$ ensures plane-wave
asymptotics at both ends of the acoustic time axis for $k>0$.

The normalized in- and out-modes are defined by the
positive-frequency boundary conditions\footnote{For $X=h$, the following relations apply to each tensor polarization.}
\begin{equation}
    \begin{split}
         w_{X,k}^{\rm in}(y_X)
    &\to
    \frac{e^{-iky_X}}{\sqrt{2k}},
    \qquad y_X\to-\infty,
   \\
    w_{X,k}^{\rm out}(y_X)
    &\to
    \frac{e^{-iky_X}}{\sqrt{2k}},
    \qquad y_X\to+\infty.
    \label{eq:in_out_channel_modes}
    \end{split}
\end{equation}

Since the mode equation is linear and has real coefficients, the
pair $\{w_{X,k}^{\rm out},w_{X,k}^{{\rm out}*}\}$ forms a basis of complex
solutions. Consequently, the in-mode can be expressed as a
Bogoliubov transformation,
\begin{align}
    w_{X,k}^{\rm in}(y_X)
    =
    \alpha_{X,k} w_{X,k}^{\rm out}(y_X)
    +
    \beta_{X,k} w_{X,k}^{{\rm out}*}(y_X),
    \label{eq:channel_bogoliubov}
\end{align}
thus we get
\begin{equation*}
    w_{X,k}^{\rm in}(y_X)\to
    \frac{1}{\sqrt{2k}}
    \left(
        \alpha_{X,k} e^{-iky_X}
        +
        \beta_{X,k} e^{iky_X}
    \right),
    \qquad
    y_X\to+\infty.
\end{equation*}
The Bogoliubov coefficients are not independent, as follows
from the conservation of the Wronskian associated with
the mode equation \eqref{eq:canonical_mode_equation}.
For any two solutions $f$ and $g$, the Wronskian is defined as
\begin{align}
    \operatorname{Wr}_{y_X}[f,g]
    \equiv
    f\,\partial_{y_X} g
    -
    (\partial_{y_X} f)\,g. \nonumber
\end{align}
The positive-frequency normalization in the asymptotic past gives
\begin{align}
    \operatorname{Wr}_{y_X}
    \left[
        w_{X,k}^{\rm in},
        w_{X,k}^{{\rm in}*}
    \right]
    =i. \nonumber
\end{align}
Evaluating the same Wronskian using the future asymptotic expansion
yields
\begin{align}
    \operatorname{Wr}_{y_X}
    \left[
        w_{X,k}^{\rm in},
        w_{X,k}^{{\rm in}*}
    \right]
    =
    i\left(
        |\alpha_{X,k}|^2-|\beta_{X,k}|^2
    \right). \nonumber
\end{align}
The conservation of the Wronskian then yields the following relation between the Bogoliubov coefficients:\footnote{The relative minus
sign originates from the opposite symplectic norms of the
positive- and negative-frequency modes. This relation also
guarantees that the Bogoliubov transformation preserves the
canonical commutation relations.}
\begin{align}
    |\alpha_{X,k}|^2-|\beta_{X,k}|^2=1.
    \label{eq:channel_wronskian}
\end{align}

For each real perturbation degree of freedom in a spatially
homogeneous background, including the scalar mode or one tensor
polarization, the corresponding annihilation operators are related by
\begin{equation*}
      a_{X,\mathbf{k}}^{\rm out}
    =\alpha_{X,k}  a_{X,\mathbf{k}}^{\rm in}
    +\beta_{X,k}^*
      a_{X,-\mathbf{k}}^{\rm in\dagger}, \qquad  a_{X,\mathbf{k}}^{\rm in}
    |0,\mathrm{in}\rangle=0.
\end{equation*}
Using the canonical commutation relations, the
expectation value of the out-particle number operator
in the in-vacuum is
\begin{align}
    n_{X,k}
    =
    \langle 0,\mathrm{in}|
     a_{X,\mathbf{k}}^{\rm out\dagger}
     a_{X,\mathbf{k}}^{\rm out}
    |0,\mathrm{in}\rangle=|\beta_{X,k}|^2.
    \label{eq:nk}
\end{align}
Here, the particle occupation number is understood
per normalized momentum mode.\footnote{Although particle number during the nonstationary evolution is not uniquely defined, since it depends on the choice of a positive-frequency mode basis, the asymptotic particle production spectrum \(n_{X,k}=|\beta_{X,k}|^2\) is uniquely determined once the in- and out-vacuum have been fixed by their respective asymptotic boundary conditions.}

\subsection{Scattering problem}

For each $X\in\{\zeta,h\}$ we use the acoustic time $y_X$ as the
spatial coordinate of the auxiliary problem in \eqref{eq:schrodinger}.
For a fixed comoving wavenumber $k>0$, we consider
a scattering solution $\psi_{X,k}(y_X)$ of the equation
$L_X\psi_{X,k}=k^2\psi_{X,k}$, where $L_X$ is the
Schrоdinger operator defined in
\eqref{eq:channel_factorization}. We choose the incoming
wave to approach the potential from the right and
normalize its amplitude to unity.
With this convention $e^{-iky_X}$ is the incident wave at
$y_X\to+\infty$, and the asymptotic conditions are
\begin{align}
    \psi_{X,k}(y_X)=
    \begin{cases}
        t_X(k)e^{-iky_X}+o(1), & y_X\to-\infty,\\[2mm]
        e^{-iky_X}+r_X(k)e^{iky_X}+o(1), & y_X\to+\infty.
    \end{cases} \nonumber
\end{align}
Here $t_X(k)$ and $r_X(k)$ are the transmission and right-reflection
amplitudes of $V_X(y_X)$.

By \eqref{eq:in_out_channel_modes} and \eqref{eq:channel_bogoliubov},
the cosmological in-mode solves the same differential equation. Its
incident coefficient at $y_X\to+\infty$ is $\alpha_{X,k}/\sqrt{2k}$.
Dividing by this coefficient gives
\begin{equation*}
    \psi_{X,k}(y_X)=\frac{\sqrt{2k}}{\alpha_{X,k}}\,
    w_{X,k}^{\rm in}(y_X),\qquad
    t_X(k)=\frac{1}{\alpha_{X,k}},\qquad
    r_X(k)=\frac{\beta_{X,k}}{\alpha_{X,k}}.
\end{equation*}
The conserved Wronskian in \eqref{eq:channel_wronskian} gives flux
conservation, $|t_X(k)|^2+|r_X(k)|^2=1$. With
$n_{X,k}=|\beta_{X,k}|^2$ from \eqref{eq:nk}, this yields
\begin{equation}\label{eq:transmission_probability}
    |t_X(k)|^2=\frac{1}{1+n_{X,k}},\qquad
    |r_X(k)|^2=\frac{n_{X,k}}{1+n_{X,k}}.
\end{equation}
In particular, $n_{X,k}=|r_X(k)|^2/|t_X(k)|^2$. Taking the logarithm
of \eqref{eq:transmission_probability} gives the quantity that enters
the trace identities for each sector,
\begin{equation}\label{eq:logrelation}
    \ln(1+n_{X,k})=-\ln|t_X(k)|^2
    =-\ln\!\left(1-|r_X(k)|^2\right)\equiv \ell_X(k).
\end{equation}

\subsection{The inverse problem and the missing phase}

So a natural question arises: for a given sector, which background quantities can be recovered from
its complex scattering amplitude, and which remain accessible if only
its particle occupation numbers are known?

For a real, sufficiently regular short-range potential, the classical inverse scattering theory provides a systematic procedure for reconstructing the potential from its spectral data. In particular, the Faddeev--Marchenko method
\cite{Marchenko:1952,Faddeev:1964,DeiftTrubowitz:1979,Marchenko:2011} establishes that the complex reflection amplitude $r_X(k)$, supplemented by the discrete bound-state energies and their norming constants whenever bound states are present, uniquely determines the potential within the appropriate class of short-range potentials \cite{Faddeev:1964,DeiftTrubowitz:1979,ChadanSabatier}. The reconstruction is accomplished by constructing an integral kernel from the scattering data, solving the corresponding Marchenko integral equation, and recovering the potential from the resulting transformation kernel.

The application of inverse scattering theory to cosmological
particle production has recently been explored in
Ref.~\cite{SchmidtFloerchinger:2026}. Let us specialize to
tensor perturbations in four-dimensional Einstein gravity
on a spatially flat FLRW background, for which
$q_h\propto a$, $c_h=1$, and $y_h=\eta$.
To establish the connection between cosmological histories
and supersymmetric partner potentials, we introduce the
notation $U_+(\eta)\equiv V_h(\eta)$ for the effective
potential given by Eq.~\eqref{eq:einstein_tensor_channel}
and denote the corresponding Schrodinger operator
\eqref{eq:channel_factorization} by $L_+$.

As noted above \eqref{eq:channel_operator_positivity}, the spectrum of $L_+$ is nonnegative, and negative-energy bound states are excluded. Since sufficiently short-range one-dimensional potentials don't support positive-energy square-integrable bound states \cite{DeiftTrubowitz:1979,ChadanSabatier}, the regular Einstein-tensor problem has no discrete bound-state
spectrum. Its scattering information is therefore specified by continuum scattering data, with the zero-energy resonance requiring separate consideration.

The absence of bound states considerably simplifies the inverse
problem: within the class of potentials considered above, no discrete
spectral data need to be supplied, and the complex reflection amplitude
$r_h(k)$ uniquely determines $U_+(\eta)$. Once the potential is known, the
scale factor is recovered as the positive, bounded solution of
\begin{align*}
   -a''(\eta)+U_+(\eta)a(\eta)=0.
\end{align*}
The asymptotically static boundary conditions select this solution
up to an overall positive normalization. At fixed origin of conformal time, the complex tensor scattering
data therefore determine the scale-factor history within the assumed
class, modulo the freedom $a(\eta)\to C a(\eta)$.

The particle-production spectrum, however, supplies less information.
Indeed, the relation \eqref{eq:transmission_probability} 
determines the reflection probability,
but doesn't  directly determine the phase of $r_h(k)$. Consequently,
the uniqueness of reconstruction from complex scattering data doesn't imply uniqueness of reconstruction from occupation numbers.
The relevant question is \textit{whether this missing phase can distinguish
different histories} within the restricted cosmological class.

The factorization established above provides an explicit answer.
In the tensor sector we write $Q\equiv Q_h=\partial_\eta-\mathcal H$, as in Eq.~\eqref{eq:channel_factorization}. The corresponding factorization associates
the initial potential with a supersymmetric partner of the form
\begin{align*}
     L_-
    =QQ^\dagger
    =-\partial_\eta^2+U_-(\eta),
    \qquad
    U_-(\eta)=\mathcal H^2(\eta)-\mathcal H'(\eta).
\end{align*}
This partner also admits a cosmological interpretation. To describe
both histories in a common notation, let
\begin{align*}
    a_\sigma(\eta)
    =C_\sigma
    \exp\left[
        \sigma\int_{\eta_0}^{\eta}\mathcal H(\tau)\,d\tau
    \right],
    \qquad
    C_\sigma>0,
    \qquad
    \sigma=\pm1.
\end{align*}
The branch $a_+$ reproduces the original scale factor up to
normalization, whereas $a_-\propto a_+^{-1}$. Their conformal
Hubble parameters and effective potentials are
\begin{align}
    \mathcal H_\sigma
    =\frac{a_\sigma'}{a_\sigma}
    =\sigma\mathcal H,
    \qquad
    U_\sigma
    =\frac{a_\sigma''}{a_\sigma}
    =\mathcal H^2+\sigma\mathcal H'. \nonumber
\end{align}
Since the original scale factor is regular, positive, and
asymptotically constant, its inverse has the same properties.
Thus, both partner potentials correspond to regular 
cosmological histories satisfying the assumed kinematic 
conditions, although their realization within a given 
gravity--matter theory must be established separately. 
The relation $\mathcal H_-=-\mathcal H_+$ implies that 
every epoch of expansion in one history corresponds 
to an epoch of contraction in the other, and vice versa.

Let $\psi_{\sigma,k}$ denote the scattering solution 
associated with the cosmological history $a_\sigma$, 
and let $t_\sigma(k)$ and $r_\sigma(k)$ be the corresponding 
transmission and reflection amplitudes, respectively. 
To establish the relation between the scattering data 
of the two partner potentials, we make use of the 
following operator identity:
\begin{align*}
    Q L_+=L_-Q,
\end{align*}
which follows directly from the factorization 
$L_+=Q^\dagger Q$ and $L_-=QQ^\dagger$.
For $k>0$, it maps a scattering solution of $L_+$ into a
solution of $L_-$ at the same energy:
\begin{align*}
     L_+\psi_{+,k}=k^2\psi_{+,k}
    \quad\to\quad
     L_-(Q\psi_{+,k})=k^2(Q\psi_{+,k}).
\end{align*}
Using the positive-frequency convention adopted for the cosmological
in-modes, we normalize the original solution to unit incidence
from the right,
\begin{equation*}
    \psi_{+,k}(\eta)\to\begin{cases}
        t_+(k)\mathrm e^{-ik\eta}, \qquad &\eta\to -\infty, \\ \mathrm e^{-ik\eta}+r_+(k)\mathrm e^{ik\eta}, \qquad& \eta\to+\infty.
    \end{cases}
\end{equation*}
Under the assumed asymptotic conditions,
$\mathcal H(\eta)\to0$ as $\eta\to\pm\infty$, so that
$Q$ acts on the asymptotic plane waves as $\partial_\eta$.
The corresponding partner solution with the same incident
normalization is therefore
\begin{align*}
    \psi_{-,k}(\eta)
    =\frac{1}{-i k}\,Q\psi_{+,k}(\eta).
\end{align*}
Its asymptotic form is
\begin{equation*}
    \psi_{-,k}(\eta)\to\begin{cases}
        t_+(k)\mathrm e^{-ik\eta}, \qquad &\eta\to -\infty, \\ \mathrm e^{-ik\eta}-r_+(k)\mathrm e^{ik\eta}, \qquad& \eta\to+\infty.
    \end{cases}
\end{equation*}
Comparison with the scattering boundary conditions yields
\begin{align*}
    t_-(k)=t_+(k),
    \qquad
    r_-(k)=-r_+(k)=\mathrm e^{\pm i\pi}r_+(k).
\end{align*}
The two histories therefore share identical transmission and reflection probabilities, but their reflection phases differ by $\pi$ whenever the reflection amplitude is nonzero.
It follows immediately that their particle-production spectra
coincide:
\begin{align}
    n_{h,k}[a_+]
    =
    n_{h,k}[a_-],
    \qquad
    k>0, \nonumber
\end{align}
Equivalently, with the irrelevant normalization of the scale
factor left implicit,
\begin{align}
    n_{h,k}[a]
    =
    n_{h,k}[a^{-1}],
    \qquad
    k>0.
    \label{eq:tensor_reciprocal_degeneracy}
\end{align}
This is an exact degeneracy of the tensor occupation numbers at
fixed comoving wavenumber. It relates histories with opposite
signs of the conformal Hubble parameter at the same conformal time.
In particular,
a bounce, where contraction is followed by expansion, is mapped
to a turnaround, where expansion is followed by contraction.
The occupation-number spectrum alone can't distinguish these
two histories in the Einstein tensor channel.

This degeneracy doesn't  contradict the uniqueness of the
inverse scattering problem. The two histories generally produce
different potentials, and their complex reflection amplitudes
are different. They become \textit{indistinguishable only after the
reflection phase is discarded}. Accordingly, $\sigma=\pm1$
labels a pair of histories compatible with the same
occupation-number spectrum; it is not an additional ambiguity
in reconstruction from complete complex scattering data.
The supersymmetric construction thus exhibits a concrete
instance of the phase-retrieval obstruction within the
cosmological class itself.

This explicit single-channel degeneracy also clarifies why it is
useful to retain both scalar and tensor perturbations. The loss of
the reflection phase is one limitation of a single occupation-number
spectrum. There is, however, another source of nonuniqueness.
Even if the effective potential of a given sector is
reconstructed exactly, it determines only the corresponding
canonical normalization function, up to an overall
normalization. In general, this function depends on several
background quantities whose individual evolution cannot be
recovered from the scattering data of a single sector.
Indeed, reconstruction of
\begin{align}
    V_X(y_X)
    =
    \frac{\partial_{y_X}^2q_X}{q_X} \nonumber
\end{align}
determines the bounded positive zero-energy solution $q_X(y_X)$, up to its
overall normalization. In the Einstein tensor sector,
Eq.~\eqref{eq:einstein_tensor_coefficients} gives
\begin{align}
    q_h\propto a. \nonumber
\end{align}
The tensor channel therefore provides a direct geometrical
reference: once its full scattering potential is known, the scale
factor is recovered up to a constant normalization within the
assumed asymptotic class.

The scalar sector probes a different combination of background
quantities. According to
Eq.~\eqref{eq:scalar_canonical_normalization},
\begin{align}
    q_\zeta
    =
    a\left(\mathcal G_\zeta\mathcal F_\zeta\right)^{1/4}. \nonumber
\end{align}
Consequently, scalar data don't in general separate the evolution
of the scale factor from the evolution of the kinetic and gradient
coefficients of the matter sector. Conversely, once the tensor
channel constrains the scale-factor history, the scalar channel
can provide information about the additional time dependence
contained in $\mathcal G_\zeta$ and $\mathcal F_\zeta$.
To compare the two reconstructed profiles at the same conformal time,
one must also specify $y_\zeta(\eta)$, or equivalently $c_\zeta(\eta)$
and a choice of time origin. Once this map and the normalizations are
fixed, $[q_\zeta(y_\zeta(\eta))/a(\eta)]^4$ gives
$\mathcal G_\zeta(\eta)\mathcal F_\zeta(\eta)$.

The two channels are therefore complementary in a precise sense.
They are not two arbitrary probes placed on an otherwise fixed
geometry, but two perturbation sectors derived from the same
background solution and the same gravity--matter Lagrangian. A
candidate cosmological history must produce scalar and tensor
canonical normalization functions that are simultaneously
compatible with that common dynamical origin. Joint scalar and
tensor information can thus exclude backgrounds or matter
evolutions that remain compatible with either channel considered
separately.

A related complementarity appears in inflationary
inverse-scattering reconstruction. The scalar and tensor spectra
probe different effective Mukhanov--Sasaki potentials and can
therefore constrain different combinations of the background
evolution \cite{Mastache:2017,MastacheHurtado:2026}. The observables
and asymptotic conditions in those studies differ from the full-line
in/out particle-production problem considered here, but the general
lesson is the same: one perturbation sector need not contain enough
independent information to determine all background functions.

The principal advantage of combining scalar and tensor
spectra is that the two sectors generally probe different
combinations of background quantities. Cosmological
histories that are indistinguishable in the tensor sector
may therefore be distinguished through their scalar
response.\footnote{The two spectra need not contain independent
information. For instance, if $q_\zeta(y)=Cq_h(by+d)$,
with constants $C,b>0$ and $d$, in their respective
acoustic coordinates, then $V_\zeta(y)=b^2V_h(by+d)$
and $n_{\zeta,k}=n_{h,k/b}$. In this special case,
the scalar spectrum reproduces the tensor spectrum
up to a rescaling of momenta.} This provides the physical motivation for
multichannel cosmological spectroscopy.
The extent to which the additional spectral information
removes the reconstruction ambiguity depends on the
underlying gravity--matter theory and the functional
relations between the effective potentials of the two
sectors. Establishing these relations and identifying
the conditions under which spectral degeneracies are
lifted constitute an important direction for further
investigation.

Even when the available spectral data are insufficient for
a unique reconstruction of the cosmological history,
they can still impose exact constraints on its evolution.
In the next section, we show how the trace identities of
scattering theory establish such constraints by relating
the particle-production spectra to integral characteristics
of the background.

\section{Trace identities as phase-blind geometric sum rules}
\label{sec:trace}
In this section, we investigate which integral characteristics
of cosmological evolution can be recovered from particle-production
spectra without knowledge of the reflection phases. To this end,
we employ the trace identities of scattering theory, which relate
the logarithmic spectral moments of scalar and tensor perturbations
to integral functionals of their respective effective potentials.
We establish the connection between these moments, the conserved
quantities of the KdV hierarchy, and the in--out effective action,
thereby revealing their mathematical and physical significance.
Finally, we show that a nontrivial evolution of the scale factor
necessarily leads to tensor particle production within the class
of backgrounds considered here, laying the groundwork for the
quantitative lower bounds derived in the next section.

\paragraph{Hierarchy of moments and the physical interpretation of selected moments.}

Trace identities relate the continuum scattering data and the
discrete bound-state spectrum of a Schrоdinger operator on the
line to local integrals of its potential. They may be viewed as
dispersive sum rules for the inverse transmission amplitude or,
equivalently, as the conserved Korteweg--de Vries invariants written
in scattering variables.

We first state the identities for a general real short-range
potential $V(y)$, without assuming its cosmological origin. At this
stage, $y$ denotes the scattering coordinate. For the physical
perturbation sectors introduced above, it will subsequently be
identified with the corresponding acoustic time $y_X$. If the
negative eigenvalues of
\begin{align}
    L=-\partial_y^2+V(y) \nonumber
\end{align}
are $E_j=-\kappa_j^2$, with $\kappa_j>0$, the first three \textit{trace
identities} read
\cite{BuslaevFaddeev:1960,Faddeev:1964,DeiftTrubowitz:1979,Takhtajan:2020hwl}
\begin{subequations}

\begin{align}
    \int_0^\infty dk\,
    \left[-\ln\left(1-|r(k)|^2\right)\right]
    &=
    \frac{\pi}{2}
    \int_{-\infty}^{\infty}dy\,V(y)
    +
    2\pi\sum_j\kappa_j,
    \label{eq:trace0_general}
    \\
    \int_0^\infty dk\,k^2
    \left[-\ln\left(1-|r(k)|^2\right)\right]
    &=
    \frac{\pi}{8}
    \int_{-\infty}^{\infty}dy\,V^2(y)
    -
    \frac{2\pi}{3}\sum_j\kappa_j^3,
    \label{eq:trace2_general}
    \\
    \int_0^\infty dk\,k^4
    \left[-\ln\left(1-|r(k)|^2\right)\right]
    &=
    \frac{\pi}{32}
    \int_{-\infty}^{\infty}dy\,
    \left[
        \left(\partial_yV\right)^2+2V^3
    \right]
    +
    \frac{2\pi}{5}\sum_j\kappa_j^5.
    \label{eq:trace4_general}
\end{align}
\end{subequations}
Here again $r(k)$ and $t(k)$ denote the reflection and transmission
amplitudes, respectively. The discrete terms in
Eqs.~\eqref{eq:trace0_general}--\eqref{eq:trace4_general} are an
essential part of the identities. In particular, for a generic
reflectionless potential the vanishing continuum contribution may
be compensated by a nonzero discrete spectrum.

Equation~\eqref{eq:logrelation} allows us to express the 
continuum contributions to the trace identities in terms 
of the particle-production spectrum. To this end, we 
introduce the logarithmic spectral moments
\begin{align}
    \mathcal M_{2m,X}
    \equiv
    \int_0^\infty dk\,k^{2m}\ell_X(k),
    \qquad
    m=0,1,2,\ldots.
    \label{eq:moment_def}
\end{align}
Each moment is understood to be defined whenever the corresponding
integral converges. Throughout the following discussion, we assume
sufficient regularity and decay for the trace identity under
consideration to apply and for all boundary terms used below to
vanish.

The moments are insensitive to the reflection phase and can
therefore be determined from occupation numbers alone. Through the
trace identities they constrain local integrals of the corresponding
effective potential $V_X(y_X)$. For a general scattering potential,
these relations also involve the negative-energy bound-state
spectrum. Their nonnegativity follows from the positive measure
\begin{align}
    d\mu_X(k)
    =
    \ell_X(k)\,dk
    =
    \ln\left(1+n_{X,k}\right)dk,
    \qquad
    k>0.
    \label{eq:spectral_measure}
\end{align}
Beyond its role in the trace identities, the logarithmic
weight $\ell_X(k)$ has a natural physical interpretation
in terms of the vacuum persistence probability
\cite{BirrellDavies,AkhmedovEtAl:2025}.
Consider first one real propagating degree of freedom
in a homogeneous background, regulated in a finite
comoving volume $\mathcal V_{\rm com}$, with the
zero-momentum mode excluded from the scattering
description.
Spatial homogeneity of the background ensures the 
conservation of comoving momentum. At quadratic order, 
particles are therefore created in pairs with opposite 
momenta $\mathbf k$ and $-\mathbf k$, as is also manifest 
in the Bogoliubov transformation of the creation and 
annihilation operators. For each independent pair, the 
probability that neither mode is occupied in the final 
state is
\begin{align}
    P_{0,\{\mathbf k,-\mathbf k\}}
    =
    \frac{1}{|\alpha_k|^2}
    =
    \frac{1}{1+n_k}.
\end{align}
The probability that the initial vacuum evolves into 
the final vacuum without producing any particles, known 
as the vacuum persistence probability,
\begin{align}
    P_{\rm vac}
    \equiv
    \left|\langle 0_{\rm out}|0_{\rm in}\rangle\right|^2,
\end{align}
is obtained by multiplying these probabilities over all 
independent momentum pairs. Taking the logarithm and 
passing to the continuum limit, we obtain, using \eqref{eq:moment_def}
\begin{align}
    -\ln P_{\rm vac}
    &=
    \frac12
    \sum_{\mathbf k\neq0}
    \ln(1+n_k)
    \longrightarrow
    \frac{\mathcal V_{\rm com}}{2}
    \int\frac{d^3k}{(2\pi)^3}
    \ln(1+n_k)
    \nonumber\\
    &=
    \frac{\mathcal V_{\rm com}}{4\pi^2}
    \mathcal M_2.
\end{align}
Here the factor $1/2$ accounts for the fact that each 
momentum pair is counted twice in the sum over all 
$\mathbf k$, while the last equality follows from 
spatial isotropy. Thus, the second logarithmic spectral 
moment $\mathcal M_2$ directly determines the vacuum 
persistence probability per unit comoving volume through
the corresponding logarithmic exponent.

For several independent real perturbation degrees of freedom, the
vacuum-persistence exponents add. With one scalar mode and two
tensor polarizations,
\begin{align}
    -\frac{\ln P_{\rm vac}}{\mathcal V_{\rm com}}
    =
    \frac{1}{4\pi^2}
    \sum_{X=\zeta,h}g_X\mathcal M_{2,X}
    =
    \frac{
        \mathcal M_{2,\zeta}
        +
        2\mathcal M_{2,h}
    }{4\pi^2}.
    \label{eq:effective_action_moment}
\end{align}
Equivalently, defining the total in--out effective action by
\begin{align}
    \langle0_{\rm out}|0_{\rm in}\rangle
    =
    e^{i\Gamma_{\rm in-out}}, \nonumber
\end{align}
we have\footnote{For a detailed discussion of the relation
between the Bogoliubov and functional integral approaches
to the imaginary part of the in--out effective action,
including the role of the asymptotic properties of the
background, see Ref.~\cite{AkhmedovEtAl:2025}.}
\begin{align}
    \frac{
        2\,\operatorname{Im}\Gamma_{\rm in-out}
    }{\mathcal V_{\rm com}}
    =
    -\frac{\ln P_{\rm vac}}{\mathcal V_{\rm com}}
    =
    \frac{
        \mathcal M_{2,\zeta}
        +
        2\mathcal M_{2,h}
    }{4\pi^2}. \nonumber
\end{align}
This quantity shouldn't  be confused with the mean number of
produced particles,
\begin{align}
    \frac{\langle N\rangle}{\mathcal V_{\rm com}}
    =
    \frac{1}{2\pi^2}
    \sum_{X=\zeta,h}g_X
    \int_0^\infty dk\,k^2n_{X,k}. \nonumber
\end{align}
When particle production is weak, such that $n_{X,k}\ll 1$,
we have $\ln(1+n_{X,k})\simeq n_{X,k}$, and the vacuum
persistence exponent approximately coincides with the
mean number of produced particle pairs.

We now apply the trace identities to the physical cosmological potentials introduced in Section~\ref{sec:scattering}, Eqs.~\eqref{eq:logarithmic_pump_rate}--\eqref{eq:riccati_potential}, for which the corresponding differential operators admit the factorized form \eqref{eq:channel_factorization}. As noted above, these operators have no negative-energy bound states, as follows from Eq.~\eqref{eq:channel_operator_positivity}. Moreover, the bounded zero-energy solution $q_X$ represents a threshold resonance rather than a normalizable bound state and therefore contributes no additional discrete terms to the trace identities \eqref{eq:trace0_general}--\eqref{eq:trace4_general}.
So, we obtain\footnote{We using
the asymptotic conditions $W_X\to0$.}
\begin{subequations}
\label{eq:physical_channel_traces}
\begin{align}
    \mathcal M_{0,X}
    &=
    \frac{\pi}{2}
    \int_{-\infty}^{\infty}
    dy_X\,W_X^2,
    \label{eq:channel_trace0}
    \\
    \mathcal M_{2,X}
    &=
    \frac{\pi}{8}
    \int_{-\infty}^{\infty}
    dy_X
    \left[
        \left(\partial_{y_X}W_X\right)^2
        +
        W_X^4
    \right],
    \label{eq:channel_trace2}
    \\
    \mathcal M_{4,X}
    &=
    \frac{\pi}{32}
    \int_{-\infty}^{\infty}
    dy_X
    \left[
        \left(\partial_{y_X}^2W_X\right)^2
        +
        10W_X^2
        \left(\partial_{y_X}W_X\right)^2
        +
        2W_X^6
    \right].
    \label{eq:channel_trace4}
\end{align}
\end{subequations}
Note that in the scalar sector they constrain the
canonical normalization function
$q_\zeta=a(\mathcal G_\zeta\mathcal F_\zeta)^{1/4}$ in scalar acoustic time.
They are therefore not, in general, functionals of the scale factor
alone.

In the tensor sector of Einstein gravity, where
$y_h=\eta$, $q_h\propto a$, and $W_h=\mathcal H$,
the trace identities \eqref{eq:physical_channel_traces}
reduce to geometric relations involving only the
conformal Hubble parameter and its derivatives:
\begin{subequations}
\begin{align}
    \mathcal M_{0,h}
    &=
    \frac{\pi}{2}
    \int_{-\infty}^{\infty}
    d\eta\,\mathcal H^2, 
    \\
    \mathcal M_{2,h}
    &=
    \frac{\pi}{8}
    \int_{-\infty}^{\infty}
    d\eta
    \left[
        (\mathcal H')^2+\mathcal H^4
    \right],
    \label{eq:tensor_trace2}
    \\
    \mathcal M_{4,h}
    &=
    \frac{\pi}{32}
    \int_{-\infty}^{\infty}
    d\eta
    \left[
        (\mathcal H'')^2
        +
        10\mathcal H^2(\mathcal H')^2
        +
        2\mathcal H^6
    \right].
\end{align}
\end{subequations}
The lowest tensor moment measures the integrated squared conformal
expansion rate. It is strictly positive for every nonconstant
regular scale-factor history in the class considered here, but is
insensitive to the sign of $\mathcal H$.

The exact reciprocal-history degeneracy
\eqref{eq:tensor_reciprocal_degeneracy} implies
\begin{align}
    \mathcal M_{2m,h}[a]
    =
    \mathcal M_{2m,h}[C/a] \nonumber
\end{align}
for every convergent moment. The degeneracy between the two cosmological histories
therefore persists at the level of the tensor spectral
moments. Distinguishing these histories requires additional
information, which may be provided by the scalar sector.

\paragraph{Relation to effective actions and KdV invariants.}
Despite discussed spectral degeneracy, the trace identities
reveal a deeper connection between cosmological particle
production, the in--out effective action, and the conserved
quantities of the KdV hierarchy. In the tensor sector of
Einstein gravity, this connection admits a particularly
simple geometric interpretation.

In four spacetime dimensions, the second tensor spectral 
moment can be expressed in terms of the spacetime curvature.
Indeed, for a spatially flat FLRW metric, we have
\begin{align}
    R
    =
    \frac{6}{a^2}\frac{a''}{a},
    \qquad
    \sqrt{-g}
    =
    a^4. \nonumber
\end{align}
Consequently,
\begin{align}
    \int d^4x\,\sqrt{-g}\,R^2
    =
    36\mathcal V_{\rm com}
    \int_{-\infty}^{\infty}
    d\eta
    \left(
        \frac{a''}{a}
    \right)^2, \nonumber
\end{align}
where $\mathcal V_{\rm com}$ is a finite comoving
volume.
Using the second tensor trace identity \eqref{eq:tensor_trace2}, we find
\begin{align}
    \mathcal M_{2,h}
    =
    \frac{\pi}{8}
    \int_{-\infty}^{\infty}
    d\eta
    \left(
        \frac{a''}{a}
    \right)^2=
    \frac{\pi}{
        288\mathcal V_{\rm com}
    }
    \int d^4x\,\sqrt{-g}\,R^2. \nonumber
\end{align}
As we shall see below, this equality determines the imaginary
part of the in--out effective action of physical tensor
perturbations on the prescribed FLRW background, rather than
the full one-loop gravitational effective action.\footnote{The full one-loop gravitational effective action has
the schematic form
\[
    \Gamma_{\text{1-loop}}[g]
    =
    \int d^4x\,\sqrt{-g}
    \left[
        c_1 R^2
        + c_2 R_{\mu\nu}R^{\mu\nu}
        + c_3 R_{\mu\nu\rho\sigma}R^{\mu\nu\rho\sigma}
    \right]
    + \Gamma_{\text{nonlocal}}[g]
    + \ldots,
\]
where $\Gamma_{\text{nonlocal}}[g]$ denotes nonlocal contributions;
for more details, see Refs.~\cite{tHooft:1974toh,Barvinsky:1990up,Donoghue:2014yha}.}
For the two tensor polarizations, the corresponding
vacuum--persistence exponent is \eqref{eq:effective_action_moment}
\begin{align}
    -\frac{
        \ln P_{{\rm vac},h}
    }{\mathcal V_{\rm com}}
    =
    \frac{
        \mathcal M_{2,h}
    }{2\pi^2}. \nonumber
\end{align}
Equivalently, if $\Gamma_h^{(2)}$ denotes the in--out effective
action of the two canonically normalized tensor polarizations at
quadratic order,
\begin{align}
    \operatorname{Im}\Gamma_h^{(2)}
    =
    \frac{1}{1152\pi}
    \int d^4x\,\sqrt{-g}\,R^2. \nonumber
\end{align}
The appearance of the same curvature-squared structure in
effective-action calculations of gravitational particle production
provides an independent consistency check on the spectral
interpretation
\cite{DobadoMaroto:1999}. The present equality follows from the
exact scattering trace identity within the stated tensor
scattering class; it is not an adiabatic or weak-production
approximation.

The weak-production limit provides a complementary check. With the
Fourier convention
\begin{align}
    \widetilde V_X(p)
    =
    \int_{-\infty}^{\infty}
    dy_X\,
    e^{-ipy_X}V_X(y_X), \nonumber
\end{align}
the first Born approximation gives
\begin{align}
    \beta_{X,k}
    =
    \frac{
        \widetilde V_X(2k)
    }{2ik}
    +
    \mathcal O(V_X^2). \nonumber
\end{align}
To quadratic order in a weak potential,
$\ln(1+n_{X,k})\simeq|\beta_{X,k}|^2$, and Parseval's identity
therefore yields
\begin{align}
    \mathcal M_{2,X}
    \simeq
    \int_0^\infty
    dk\,k^2|\beta_{X,k}|^2
=
    \frac14
    \int_0^\infty
    dk\,
    \left|
        \widetilde V_X(2k)
    \right|^2
    =
    \frac{\pi}{8}
    \int_{-\infty}^{\infty}
    dy_X\,V_X^2. \nonumber
\end{align}
This reproduces the coefficient of the exact second trace identity.\footnote{The Born approximation is used here only as a perturbative
cross-check; the trace identity itself is nonperturbative.
}

The higher moments fit into the same inverse-scattering
structure. Up to conventional normalization factors, the
local functionals
\begin{align}
    I_1[V]
    =
    \int_{-\infty}^{\infty}dy\,V,
  \qquad
    I_3[V]
=
    \int_{-\infty}^{\infty}dy\,V^2,
 \qquad
    I_5[V]
    =
    \int_{-\infty}^{\infty}dy\,
    \left[
        (\partial_yV)^2+2V^3
    \right], \nonumber
\end{align}
are the first members of the Korteweg--de Vries hierarchy
of conserved integrals. Their densities are defined up
to total derivatives. The assumed decay of the potential
and its relevant derivatives ensures that such changes
of density leave the integrals unchanged.

Under a KdV flow, the potential evolves with respect to
an auxiliary deformation parameter, distinct from the scattering coordinate $y$. The scattering evolution
preserves the transmission amplitude and the modulus of
the reflection amplitude, while the reflection phase
generally changes. The KdV integrals and the corresponding
continuum spectral moments are therefore conserved.

The same connection between local integrals and scattering
probabilities underlies the reconstruction of black-hole
greybody factors through a moment problem
\cite{LenziSopuerta:2023a,LenziSopuerta:2023b}.
In the cosmological setting, however, the effective potential is
constrained by its origin in a positive canonical normalization
function,
\begin{align}
    V_X
    =
    \frac{
        \partial_{y_X}^2q_X
    }{q_X},
    \qquad
    q_X>0, \nonumber
\end{align}
and the spectral measure describes cosmological particle production.
In the Einstein tensor sector this positive function is proportional
to the scale factor, whereas in the scalar sector it also contains
the kinetic and gradient coefficients of the matter system.
The use of KdV invariants here doesn't  assume that the cosmological
background itself evolves according to a KdV equation.

This restriction on the potential is particularly important
when considering reflectionless backgrounds. Generic
short-range reflectionless potentials can support
negative-energy bound states and have nonzero KdV
integrals even though their continuum logarithmic
measure vanishes. In the trace identities, these
integrals are then determined entirely by the discrete
spectral terms. Such potentials include the familiar
reflectionless wells associated with KdV solitons
\cite{KayMoses:1956,ZakharovFaddeev:1971}.

For the positive canonical normalization functions considered here,
the auxiliary operator has no negative-energy bound states. Equation
\eqref{eq:channel_trace0} therefore implies
\begin{align}
    n_{X,k}=0
    \quad
    \text{for all }k>0
    \quad\to\quad
    \mathcal M_{0,X}=0
    \quad\to\quad
    \int_{-\infty}^{\infty}
    dy_X\,W_X^2=0. \nonumber
\end{align}
Regularity then gives $    W_X=0,
 \;
    q_X=\mathrm{const}.$
Thus a nonconstant positive canonical normalization function in the
present class can't be reflectionless at all momenta.

In the Einstein tensor sector, $q_h\propto a$, and the result becomes
\begin{align}
    n_{h,k}=0
    \quad
    \text{for all }k>0
    \quad\to\quad
    a(\eta)=\mathrm{const}. \nonumber
\end{align}
For the scalar sector the conclusion concerns $q_\zeta$, not the scale
factor alone. A varying scale factor may be accompanied by a constant
$q_\zeta$ if the time dependence of
$\mathcal G_\zeta\mathcal F_\zeta$ compensates that of $a^4$. Whether such
a compensation is dynamically possible while maintaining stability
and perturbative control is a model-dependent question.

The preceding conclusion is qualitative. It shows that exact
transparency of a nonconstant canonical normalization function is
impossible within the positive, no-bound-state class considered here,
but it doesn't  determine how small the particle production can be.
In particular, the statement $   n_{h,k}\not\equiv0$
doesn't by itself provide a quantitative lower bound on the magnitude
of the tensor response.

A quantitative statement requires additional information about the
background evolution. If no timescale is fixed, a given change of the
scale factor may be spread over an increasingly long conformal-time
interval, and the resulting excitation may become correspondingly
small. We shall therefore consider histories for which both the
logarithmic contraction depth,
\begin{align}
    A
    =
    \ln\frac{a_i}{a_{\min}},
    \qquad
    A>0, \nonumber
\end{align}
and the total conformal duration $T$ of the contraction and subsequent
re-expansion are fixed.

At this point the distinction between the scalar and tensor sectors
becomes essential. Since $    q_\zeta
    =
    a\left(\mathcal G_\zeta\mathcal F_\zeta\right)^{1/4},$
a lower bound expressed only in terms of the scale-factor evolution
can't be universal in the scalar sector without specifying the
underlying gravity--matter theory. We therefore specialize in the next
section to the Einstein tensor sector, for which $    q_h\propto a,
 \;
    W_h=\mathcal H,$
and the second trace identity is given by
Eq.~\eqref{eq:tensor_trace2}.
The question is then whether the right-hand side can approach zero
when the detailed time dependence of $a(\eta)$ is varied while $A$,
$T$, and the endpoint conditions are kept fixed. We shall show that it
\textit{can't}: a contraction of nonzero depth completed within a finite
conformal time necessarily produces a strictly positive integrated
tensor response.

\section{Lower bounds on tensor particle production during finite contraction}
\label{sec:cost}

The zeroth trace identity derived in the previous section shows that
a nonconstant positive canonical normalization function can't be
transparent at all momenta. In the Einstein tensor sector, where the
canonical normalization is proportional to the scale factor, this
means that a nontrivial evolution of $a(\eta)$ necessarily excites at
least some tensor modes. This conclusion is qualitative: it excludes
an exactly vanishing occupation spectrum $n_{h,k}\equiv0,$
but doesn't determine how small the excitation can be.

A quantitative statement requires one to specify which properties of
the background are kept fixed. If the same change of the scale factor
is spread over an arbitrarily long conformal-time interval, the
evolution can become increasingly slow and the final excitation can
approach zero. We shall therefore fix both the logarithmic depth of the
contraction and the conformal time available for the contraction and
the subsequent re-expansion. The trace identity will then imply a
strictly positive lower bound that is independent of the detailed
shape of the scale factor.

Throughout this section, $\mathcal M_{2,h}$ denotes the logarithmic
spectral moment for one tensor polarization. The two polarizations are
included explicitly when we discuss the total number of tensor quanta
and the tensor vacuum-persistence probability.

\paragraph{Geometry and assumptions.}
In the notation of
\eqref{eq:einstein_tensor_coefficients}--\eqref{eq:einstein_tensor_channel},
the constant $C_h$ drops out of the mode equation. The
canonically normalized tensor modes therefore satisfy
\begin{align}
    w_{h,k}''
    +
    \left[
        k^2-\frac{a''}{a}
    \right]
    w_{h,k}
    =
    0.
    \label{eq:tensor_mode_finite_contraction}
\end{align}
We consider a scale factor that is exactly constant before and after
a finite interval of nontrivial evolution. We choose the beginning of
that interval to be $\eta=0$ and denote its end by $\eta=T$. Thus,
\begin{align}
    a(\eta)=a_i,
    \qquad
    \mathcal H(\eta)=0,
    \qquad\eta \in(-\infty,0]\cup[T,+\infty). \nonumber
\end{align}
The static exterior regions provide unambiguous positive-frequency
in- and out-modes and give a precise meaning to the duration $T$.
They are an idealization of stationary asymptotic regimes and should
not be identified with a realistic radiation-dominated, matter-dominated,
or reheating epoch, all of which have a time-dependent scale factor.

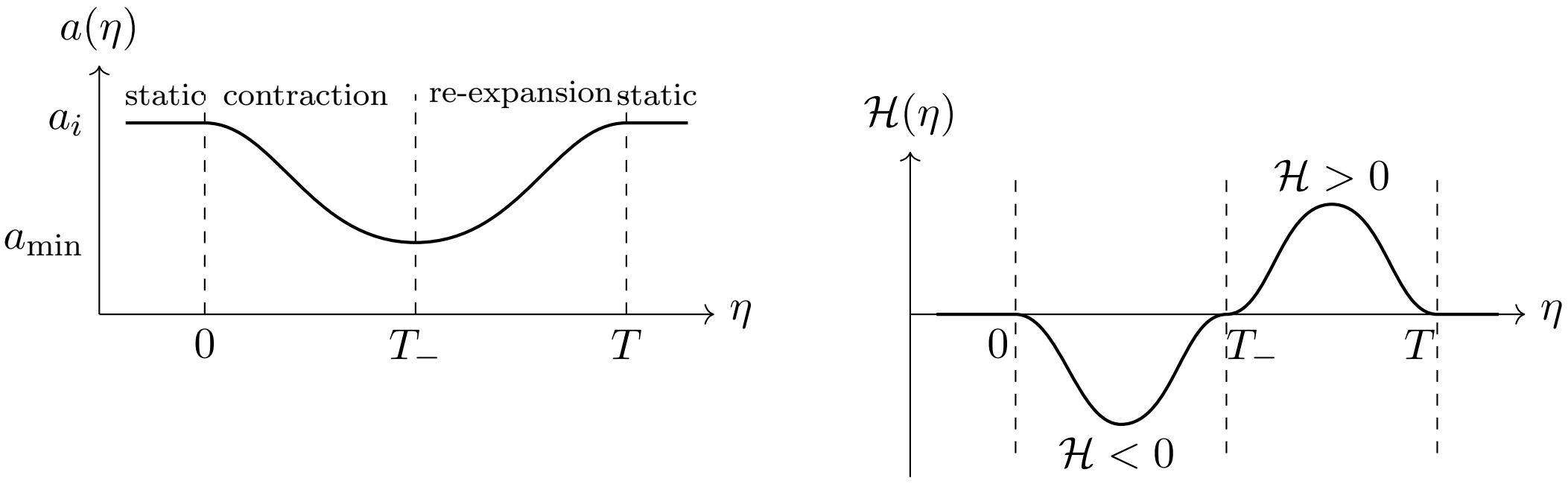
\begin{figure}[t]
    \centering
    \begin{tikzpicture}[x=0.78cm,y=0.85cm]
        \begin{scope}
            \draw[->] (0,0) -- (7,0) node[right] {$\eta$};
            \draw[->] (0,0) -- (0,2.6) node[above] {$a(\eta)$};

            \draw[thick]
                (0.3,2.0) -- (1.2,2.0)
                .. controls (2.0,2.0) and (2.4,0.75) .. (3.6,0.75)
                .. controls (4.8,0.75) and (5.2,2.0) .. (6.0,2.0)
                -- (6.7,2.0);

            \draw[dashed] (1.2,0) -- (1.2,2.3);
            \draw[dashed] (3.6,0) -- (3.6,2.3);
            \draw[dashed] (6.0,0) -- (6.0,2.3);

            \node[below] at (1.2,0) {$0$};
            \node[below] at (3.6,0) {$T_-$};
            \node[below] at (6.0,0) {$T$};

            \node[left] at (0,2.0) {$a_i$};
            \node[left] at (0,0.75) {$a_{\min}$};

            \node at (0.75,2.3) {\scriptsize static};
            \node at (2.35,2.3) {\scriptsize contraction};
            \node at (4.80,2.3) {\scriptsize re-expansion};
            \node at (6.35,2.3) {\scriptsize static};
        \end{scope}

        \begin{scope}[xshift=7.2cm]
            \draw[->] (0,0) -- (7,0) node[right] {$\eta$};
            \draw[->] (0,-1.7) -- (0,1.7)
                node[above] {$\mathcal H(\eta)$};

            \draw[thick]
                (0.3,0) -- (1.2,0)
                .. controls (1.7,0) and (1.9,-1.15) .. (2.4,-1.15)
                .. controls (3.0,-1.15) and (3.1,0) .. (3.6,0)
                .. controls (4.1,0) and (4.2,1.15) .. (4.8,1.15)
                .. controls (5.4,1.15) and (5.5,0) .. (6.0,0)
                -- (6.7,0);

            \draw[dashed] (1.2,-1.45) -- (1.2,1.45);
            \draw[dashed] (3.6,-1.45) -- (3.6,1.45);
            \draw[dashed] (6.0,-1.45) -- (6.0,1.45);

            \node[below] at (1.0,0) {$0$};
            \node[below] at (3.9,0) {$T_-$};
            \node[below] at (5.8,0) {$T$};

            \node at (2.35,-1.45) {$\mathcal H<0$};
            \node at (4.80,1.45) {$\mathcal H>0$};
        \end{scope}
    \end{tikzpicture}

    \caption{A schematic finite contraction followed by re-expansion.
    The left panel shows the scale factor, while the right panel
    shows the corresponding conformal Hubble parameter.
    The scale factor is constant outside the interval $0<\eta<T$,
    decreases from $a_i$ to $a_{\min}=a_i e^{-A}$ during the first
    stage, and returns to $a_i$ during the second stage.
    The figure is schematic and does not represent the particular
    history that gives the least value of the logarithmic moment.}
    \label{fig:finite_contraction_geometry}
\end{figure}

During the first part of the evolution, the scale factor contracts
from $a_i$ to a minimum value $a_{\min}$. We denote the conformal
duration of this stage by $T_-$. During the second part it re-expands
to $a_i$ over a conformal duration $T_+$, so that $    T=T_-+T_+.$
The logarithmic contraction depth is
\begin{align}
    A
    =
    \ln\frac{a_i}{a_{\min}}
    >0,
    \qquad
    a_{\min}=a_i e^{-A}.
    \label{eq:contraction_depth}
\end{align}
We assume that the scale factor reaches the minimum smoothly and
impose $    \mathcal H(0)
    =
    \mathcal H(T_-)
    =
    \mathcal H(T)
    =
    0.$
For a monotonic contraction followed by monotonic re-expansion,
$\mathcal H$ is negative on the first interval and positive on the
second. The bounds below require only the endpoint conditions and
the corresponding net logarithmic changes of the scale factor.
The geometry under consideration is illustrated schematically in
Fig.~\ref{fig:finite_contraction_geometry}.

Using the definition of the conformal Hubble, the depth $A$ may equivalently be
written as the signed area,
\begin{equation}\label{eq:depth_as_hubble_integral}
    \int_0^{T_-}
    d\eta\,\mathcal H(\eta)
    =
    \ln\frac{a_{\min}}{a_i}
    =
    -A,
\qquad
    \int_{T_-}^{T}
    d\eta\,\mathcal H(\eta)
    =
    \ln\frac{a_i}{a_{\min}}
    =
    A.
\end{equation}

For one tensor polarization, the second trace identity gives
\begin{align}
    \mathcal M_{2,h}
    &=
    \int_0^\infty
    dk\,k^2\ln\left(1+n_{h,k}\right)=
    \frac{\pi}{8}
    \int_{-\infty}^{\infty}
    d\eta\,
    \left(
        \frac{a''}{a}
    \right)^2. \nonumber
\end{align}
Using \eqref{eq:einstein_tensor_channel}
we find
\begin{align}
    \left(
        \mathcal H'+\mathcal H^2
    \right)^2
    =
    (\mathcal H')^2
    +
    \mathcal H^4
    +
    \frac{2}{3}
    \left(
        \mathcal H^3
    \right)'. \nonumber
\end{align}
The total derivative gives no contribution because $\mathcal H$
vanishes in the initial and final static regions. Consequently,
\begin{align}
    \mathcal M_{2,h}
    =
    \frac{\pi}{8}
    \int_0^T
    d\eta\,
    \left[
        (\mathcal H')^2+\mathcal H^4
    \right].
    \label{eq:tensor_trace_for_finite_contraction}
\end{align}
Both terms on the right-hand side are nonnegative. The first becomes
large when the rate of contraction or expansion changes rapidly,
whereas the second becomes large when the magnitude of that rate is
large. The fixed integrals in
Eqs.~\eqref{eq:depth_as_hubble_integral} prevent both contributions
from becoming arbitrarily small when the durations $T_-$ and $T_+$
are held fixed.

\paragraph{A lower bound for a single segment.}
We first consider one segment of the history, of conformal duration
$L$, on which the scale factor changes by a logarithmic amount of
magnitude $A$. For a contracting segment we may choose its endpoints
to be $\eta=0$ and $\eta=L$, so that
\begin{align}
    \mathcal H(0)
    =
    \mathcal H(L)
    =
    0,
    \qquad
    \int_0^L
    d\eta\,\mathcal H(\eta)
    =-
    A. \nonumber
\end{align}
The same derivation applies to an expanding segment after reversing
the sign of $\mathcal H$.

The endpoint conditions allow us to integrate by parts:
\begin{align}
    \int_0^L
    d\eta\,
    \left(
        \eta-\frac{L}{2}
    \right)
    \mathcal H'
    &=
    -\int_0^L
    d\eta\,\mathcal H
    =
    A. \nonumber
\end{align}
The Cauchy--Schwarz inequality therefore gives
\begin{align}
    A^2
    &\leq
    \left[
        \int_0^L
        d\eta\,
        \left(
            \eta-\frac{L}{2}
        \right)^2
    \right]
    \left[
        \int_0^L
        d\eta\,
        (\mathcal H')^2
    \right]=
    \frac{L^3}{12}
    \int_0^L
    d\eta\,
    (\mathcal H')^2. \nonumber
\end{align}
It follows that
\begin{align}
    \int_0^L
    d\eta\,
    (\mathcal H')^2
    \geq
    \frac{12A^2}{L^3}.
    \label{eq:derivative_lower_bound}
\end{align}
This inequality expresses a simple fact: a function that begins and
ends at zero, but has a fixed nonzero integral, can't have an
arbitrarily small derivative over an interval of fixed length.

A second estimate follows from Holder's inequality:\footnote{We mean the standard bound
\[
\left|\int_0^L f(\eta)\,d\eta\right|
\leq
L^{3/4}
\left[\int_0^L |f(\eta)|^4\,d\eta\right]^{1/4},
\]
applied here to $f=\mathcal H$.}
\begin{align} \label{eq:quartic_lower_bound}
    A^4
    =
    \left|
        \int_0^L
        d\eta\,\mathcal H
    \right|^4
    \leq
    L^3
    \int_0^L
    d\eta\,\mathcal H^4\to    \int_0^L
    d\eta\,\mathcal H^4
    \geq
    \frac{A^4}{L^3}.
\end{align}
This estimate states that a function with a prescribed area can't
have an arbitrarily small fourth power when the interval length is
fixed.

Adding Eqs.~\eqref{eq:derivative_lower_bound} and
\eqref{eq:quartic_lower_bound}, we obtain
\begin{align}
    \int_0^L
    d\eta\,
    \left[
        (\mathcal H')^2+\mathcal H^4
    \right]
    \geq
    \frac{12A^2+A^4}{L^3}.
    \label{eq:segment_bound}
\end{align}
Notes, that the two separate inequalities can't be saturated simultaneously for
$A>0$. Equality in Eq.~\eqref{eq:derivative_lower_bound} requires a
parabolic conformal Hubble rate, whereas equality in
Eq.~\eqref{eq:quartic_lower_bound} would require a constant function
almost everywhere. The coefficient $12A^2+A^4$ is therefore a simple
closed-form lower bound, rather than the exact least value of the
integral.

\paragraph{Contraction followed by re-expansion.}
We now apply Eq.~\eqref{eq:segment_bound} to both parts of the
history. The contracting segment has duration $T_-$ and logarithmic
change $-A$, while the expanding segment has duration $T_+$ and
logarithmic change $A$. Since the integrand in
Eq.~\eqref{eq:tensor_trace_for_finite_contraction} is local in time,
the contributions of the two intervals add:
\begin{align}
    \mathcal M_{2,h}
    \geq
    \frac{\pi}{8}
    \left(12A^2+A^4\right)
    \left(
        \frac{1}{T_-^3}
        +
        \frac{1}{T_+^3}
    \right).
    \label{eq:two_segment_tensor_bound}
\end{align}
This addition doesn't  assume that particles produced during the
contraction and the re-expansion contribute incoherently. The final
occupation number $n_{h,k}$ is determined by the full history and may
contain interference between its different stages. Such interference
is already included in the exact trace identity. What is being added
in Eq.~\eqref{eq:two_segment_tensor_bound} are the two parts of the
local geometric integral on the right-hand side of
Eq.~\eqref{eq:tensor_trace_for_finite_contraction}.
For a fixed total duration $T=T_-+T_+$, the right-hand
side is minimized when contraction and re-expansion
take equal amounts of conformal time. We therefore obtain
\begin{align}
    \frac{1}{T_-^3}
    +
    \frac{1}{T_+^3}
    \geq
    \frac{16}{T^3}. \nonumber
\end{align}
The right-hand side is smallest when the two durations are equal,
\begin{align}
    T_-=T_+=\frac{T}{2}. \nonumber
\end{align}
We therefore obtain
\begin{align}
    \mathcal M_{2,h}
    \geq
    \frac{2\pi}{T^3}
    \left(
        12A^2+A^4
    \right).
    \label{eq:symmetric_bound}
\end{align}
Equation~\eqref{eq:symmetric_bound} is the first form of the main
result. It applies to every history satisfying the assumptions stated
above, independently of the detailed time dependence of $a(\eta)$.
At fixed depth $A$, the lower bound decreases as $T^{-3}$ and
therefore approaches zero when the evolution is made arbitrarily
slow. At fixed duration, it grows quadratically for shallow
contraction and contains an additional quartic contribution when the
logarithmic depth becomes large.

\paragraph{The least possible logarithmic moment.}
The exact least value of the geometric integral for one segment may
be characterized by separating its duration from its dimensionless
shape. Let
\begin{align}
    x=\frac{\eta}{L},
    \qquad
    h(x)=L\mathcal H(\eta),
    \qquad
    \eta=Lx. \nonumber
\end{align}
The variable $x$ runs from zero to one and measures the fraction of
the segment duration that has elapsed. The function $h$ is
dimensionless and has the direct interpretation
\begin{align}
    h(x)
    =
    \frac{d\ln a}{dx}. \nonumber
\end{align}
For a contracting segment,
\begin{align}
    h(0)=h(1)=0,
    \qquad
    \int_0^1
    dx\,h(x)
    =
    -A. \nonumber
\end{align}
Moreover,
\begin{align}
    \mathcal H(\eta)
    =
    \frac{h(x)}{L},
    \qquad
    \mathcal H'(\eta)
    =
    \frac{h'(x)}{L^2},
    \qquad
    d\eta=L\,dx, \nonumber
\end{align}
and hence
\begin{align}
    \int_0^L
    d\eta\,
    \left[
        (\mathcal H')^2+\mathcal H^4
    \right]
    =
    \frac{1}{L^3}
    \int_0^1
    dx\,
    \left[
        (h')^2+h^4
    \right]. \nonumber
\end{align}
This relation isolates the entire dependence on the duration in the
factor $L^{-3}$.

We define the dimensionless function
\begin{align}
    \mathcal F(A)
    \equiv
    \min_{\substack{
        h\in H_0^1(0,1)\\
        \int_0^1 h\,dx=-A
    }}
    \int_0^1
    dx\,
    \left[
        (h')^2+h^4
    \right].
    \label{eq:Fdef}
\end{align}
Here $H_0^1(0,1)$ is the space of continuous functions with
square-integrable first derivative and vanishing endpoint values.
The derivative term controls rapid variations of $h$, while the
quartic term controls its magnitude. The functional is strictly
convex on the affine set defined by the integral constraint, and
therefore the minimum is attained by a unique function, which we
denote by $h_A$.

Introducing a Lagrange multiplier $\lambda$, the function $h_A$
satisfies
\begin{align}
    -2h_A''
    +
    4h_A^3
    +
    \lambda
    =
    0,
    \qquad
    h_A(0)=h_A(1)=0,
    \qquad
    \int_0^1
    dx\,h_A(x)
    =
    -A.
    \label{eq:least_segment_equation}
\end{align}
For $A>0$, the minimizing function is negative in the interior and
symmetric about the midpoint,
\begin{align}
    h_A(x)=h_A(1-x). \nonumber
\end{align}
The expanding segment is described by $-h_A$ and has the same value
of the integral because the functional is invariant under
$h\rightarrow-h$.

It follows that
\begin{align}
    \mathcal M_{2,h}
    &\geq
    \frac{\pi\mathcal F(A)}{8}
    \left(
        \frac{1}{T_-^3}
        +
        \frac{1}{T_+^3}
    \right)
    \geq
    \frac{2\pi}{T^3}
    \mathcal F(A).
    \label{eq:sharp_tensor_bound}
\end{align}
The second line is the sharp lower bound in the natural relaxed
function space. It replaces the elementary coefficient
$12A^2+A^4$ by the universal function $\mathcal F(A)$.

For a shallow contraction, the solution of
Eq.~\eqref{eq:least_segment_equation} begins as
\begin{align}
    h_A(x)
    =
    -6Ax(1-x)
    +
    \mathcal O(A^3), \nonumber
\end{align}
and the corresponding value of the functional is
\begin{align}
    \mathcal F(A)
    =
    12A^2
    +
    \frac{72}{35}A^4
    +
    \mathcal O(A^6). \nonumber
\end{align}
The same parabolic function may be used as a trial function at
arbitrary $A$, giving the global estimates
\begin{align}
    12A^2+A^4
    <
    \mathcal F(A)
    \leq
    12A^2+\frac{72}{35}A^4,
    \qquad
    A>0. \nonumber
\end{align}
The strict lower inequality reflects the incompatibility of the
equality conditions in the Cauchy--Schwarz and Holder estimates.

There is a minor regularity subtlety in interpreting the function
$h_A$ as a complete cosmological history. A first integral of
Eq.~\eqref{eq:least_segment_equation} gives
\begin{align}
    h_A'(0)
    =
    -\sqrt{3\mathcal F(A)},
    \qquad
    h_A'(1)
    =
    \sqrt{3\mathcal F(A)}
    \label{eq:minimizer_endpoint_slopes}
\end{align}
for the contracting segment. Thus, although $h_A$ itself vanishes
at the endpoints, its derivative doesn't. Extending this function
by zero into the static exterior regions produces a continuous
conformal Hubble rate with a finite jump in its derivative, and
therefore a finite jump in the tensor potential
\begin{align}
    V_h
    =
    \mathcal H'+\mathcal H^2. \nonumber
\end{align}
The logarithmic moment $\mathcal M_{2,h}$ remains finite for such a
history.

If one requires the scale factor to join smoothly onto exactly
static exterior regions, additional endpoint conditions must be
imposed. Smooth histories with the same depth and duration can
approach the right-hand side of
Eq.~\eqref{eq:sharp_tensor_bound} arbitrarily closely, but they do
not generally attain it. Accordingly, the value
\begin{align}
    \frac{2\pi}{T^3}\mathcal F(A) \nonumber
\end{align}
is the minimum in the relaxed $H^1$ class and the infimum in the
smaller class of histories that are smoothly joined to exactly
static regions.

\paragraph{Vacuum persistence and the number of tensor quanta.}
The logarithmic moment $\mathcal M_{2,h}$ has a direct interpretation
in terms of the probability that the tensor perturbations remain in
their vacuum state. Let
\begin{align}
    P_{{\rm vac},h}
    =
    \left|
        {}_h\langle
        0,\mathrm{out}
        |
        0,\mathrm{in}
        \rangle_h
    \right|^2 \nonumber
\end{align}
be the probability that a state prepared with no early-time tensor
quanta is found to contain no late-time tensor quanta after the
complete evolution. The in- and out-vacua refer to the two
asymptotically static regions and shouldn't  be confused with a
statement that the classical geometry itself remains unchanged.

Restricting Eq.~\eqref{eq:effective_action_moment} to the
two tensor polarizations and employing the lower bound
\eqref{eq:sharp_tensor_bound}, we obtain
\begin{align}
    P_{{\rm vac},h}
    &\leq
    \exp\left[
        -\frac{
            \mathcal V_{\rm com}
        }{
            \pi T^3
        }
        \mathcal F(A)
    \right]
   \leq
    \exp\left[
        -\frac{
            \mathcal V_{\rm com}
        }{
            \pi T^3
        }
        \left(
            12A^2+A^4
        \right)
    \right]. \nonumber
\end{align}
In an infinite spatial volume the probability of producing no
particles anywhere generally vanishes whenever the excitation
density is nonzero. The intensive quantity
$-\ln P_{{\rm vac},h}/\mathcal V_{\rm com}$ is therefore the more
useful physical measure.

The mean number of produced tensor quanta is a different quantity.
For the two tensor polarizations, the comoving number density is
\begin{align}
    \nu_{h,\mathrm{com}}
    =
    \frac{2}{2\pi^2}
    \int_0^\infty
    dk\,k^2n_{h,k}
    =
    \frac{1}{\pi^2}
    \int_0^\infty
    dk\,k^2n_{h,k}. \nonumber
\end{align}
Since
\begin{align}
    n\geq\ln(1+n),
    \qquad n\geq0, \nonumber
\end{align}
we have
\begin{align}
    \nu_{h,\mathrm{com}}
    &\geq
    \frac{
        \mathcal M_{2,h}
    }{
        \pi^2
    }
   \geq
    \frac{
        2\mathcal F(A)
    }{
        \pi T^3
    }.
    \label{eq:tensor_number_bound_comoving}
\end{align}
Using the elementary estimate for $\mathcal F(A)$ gives the simpler,
but weaker, result
\begin{align}
    \nu_{h,\mathrm{com}}
    \geq
    \frac{2}{\pi T^3}
    \left(
        12A^2+A^4
    \right). \nonumber
\end{align}

Because the final scale factor is $a_i$, the corresponding physical
number density in the final static region is
\begin{align}
    \nu_{h,\mathrm{phys}}
    =
    \frac{
        \nu_{h,\mathrm{com}}
    }{
        a_i^3
    }
    \geq
    \frac{
        2\mathcal F(A)
    }{
        \pi a_i^3T^3
    }.
    \label{eq:tensor_number_bound_physical}
\end{align}
Equations~\eqref{eq:tensor_number_bound_comoving} and
\eqref{eq:tensor_number_bound_physical} are integral statements.
They don't imply a nonzero lower bound on $n_{h,k}$ at every
individual momentum. The spectrum may contain isolated transmission
resonances or interference minima, but its momentum-integrated
occupation can't fall below the stated value.

\paragraph{Scope and limitations.}
The bounds \eqref{eq:symmetric_bound},
\eqref{eq:sharp_tensor_bound},
\eqref{eq:tensor_number_bound_comoving}, and
\eqref{eq:tensor_number_bound_physical} constrain
momentum-integrated quantities rather than individual
mode occupation numbers. They don't determine where in momentum space
the production is concentrated, and they don't provide a pointwise
inequality of the form $    n_{h,k}\geq f(k).$
Consequently, a comparison with a finite observational or effective
field theory momentum range requires additional control of the
unobserved infrared and ultraviolet parts of the spectrum.

The particle number considered here characterizes the
asymptotic quantum state and is defined with respect to
the positive-frequency mode bases in the initial and final
static regions. No notion of particle number during the
nonstationary evolution is required, since its definition
would generally depend on the choice of a time-dependent
mode basis.

It is also important to recall that $T$ denotes the duration
of the evolution in conformal time. Formulating an analogous
bound at fixed cosmic time requires a separate analysis,
since the relation $dt=a(\eta)\,d\eta$ introduces an
additional dependence on the scale-factor profile.
Similarly, for cosmological histories with infinite temporal
tails, identifying a characteristic timescale with $T$
requires an additional prescription.

The generality of the derived bounds stems from the fact
that no background field equations have been imposed.
They are therefore kinematic results applicable to the
class of regular positive scale factors considered here
with Einstein-gravity tensor dynamics. The realization of
such histories within a consistent gravity--matter theory,
as well as their stability and perturbative consistency,
must be established separately.

Finally, our analysis treats the background geometry as
prescribed and neglects the backreaction of the produced
tensor quanta. Assessing their influence on the cosmological
evolution requires a calculation of the renormalized
energy--momentum tensor together with the background field
equations of the underlying theory. In particular, knowledge
of the asymptotic particle-production spectrum alone is
insufficient to determine the quantum stress tensor
throughout the bounce. The potential importance of interaction effects beyond
the quadratic approximation has been demonstrated
explicitly for a self-interacting scalar field in an
asymptotically static FLRW spacetime
\cite{AkhmedovAnempodistov:2022}.

The function $h_A$ found above gives the least possible value of the
logarithmic moment $\mathcal M_{2,h}$ in the relaxed class. This does
not mean that it gives the least possible radiated energy. The energy
of massless out-quanta contains one additional power of momentum,
\begin{align}
    \rho_{h,\mathrm{out}}
    \propto
    \int_0^\infty
    dk\,k^3n_{h,k}, \nonumber
\end{align}
and is therefore more sensitive to the ultraviolet part of the
spectrum than either $\mathcal M_{2,h}$ or the particle number.

This distinction becomes especially important for the relaxed
history that attains $\mathcal F(A)$. When it is joined directly to
exactly static exterior regions, the nonzero endpoint slopes in
Eq.~\eqref{eq:minimizer_endpoint_slopes} produce finite jumps in
$V_h$. Such jumps generically lead at large momentum to
\begin{align}
    \beta_{h,k}
    =
    \mathcal O(k^{-2}),
    \qquad
    n_{h,k}
    =
    \mathcal O(k^{-4}). \nonumber
\end{align}
The integrals
\begin{align}
    \int^\infty
    dk\,k^2\ln(1+n_{h,k}),
    \qquad
    \int^\infty
    dk\,k^2n_{h,k} \nonumber
\end{align}
then converge, whereas the energy integral can behave as
\begin{align}
    \int^\infty
    dk\,k^3n_{h,k}
    \sim
    \int^\infty
    \frac{dk}{k} \nonumber
\end{align}
and need not be finite. Smoothly joining the active evolution to the
static regions improves the ultraviolet falloff and can restore a
finite energy, but the resulting histories only approach the
infimum of $\mathcal M_{2,h}$. Thus the least logarithmic moment,
the least mean particle number, and the least radiated energy are
three different questions.

Finally, the lower bound becomes an exclusion criterion only when it
is combined with an independently justified upper bound. Suppose, for
example, that a concrete theory, a backreaction requirement, or an
observational constraint implies
\begin{align}
    \mathcal M_{2,h}
    \leq
    B,
    \qquad
    B>0. \nonumber
\end{align}
Compatibility with Eq.~\eqref{eq:sharp_tensor_bound} then requires
\begin{align}
    B
    \geq
    \frac{
        2\pi
    }{
        T^3
    }
    \mathcal F(A).
    \label{eq:compatibility_condition}
\end{align}
Equivalently,
\begin{align}
    T
    \geq
    \left[
        \frac{
            2\pi\mathcal F(A)
        }{
            B
        }
    \right]^{1/3}. \nonumber
\end{align}
If Eq.~\eqref{eq:compatibility_condition} is violated, then no
history satisfying the assumptions of this section can have the
prescribed depth, duration, and upper bound simultaneously. Without
an independent upper bound, the present result doesn't  exclude a
bounce model; it establishes the irreducible integrated tensor
excitation associated with the specified finite contraction.

\section{Trace identities and particle production in bouncing cosmologies}
\label{sec:explicit_bounce_checks}

We illustrate two complementary consequences of the scattering formulation. The second trace identity, Eq.~\eqref{eq:tensor_trace2}, provides an exact relation between the logarithmic particle-production moment and a local functional of the scale factor. The sharp depth--duration bound, Eq.~\eqref{eq:sharp_tensor_bound}, applies more restrictively to histories that evolve between two static regions within a prescribed conformal-time interval. These statements can be tested independently: a smooth radiation bounce with noncompact temporal support tests the former, while an explicitly matched finite-duration history tests both.

Throughout this section, $n_k$ and $\mathcal M_2$ refer to a single real degree of freedom obeying the mode equation \eqref{eq:tensor_mode_finite_contraction}. This is the auxiliary scattering problem shared by a massless minimally coupled scalar and one tensor polarization in Einstein gravity. The examples below test this mode equation; they don't establish that the tensor actions of the quantum-cosmological models from which the backgrounds originate coincide with the Einstein tensor action.

\subsection{A Wheeler--DeWitt radiation bounce}
\label{sec:wdw_bounce_check}

We first consider a radiation bounce for which both tensor perturbations \cite{PeterPinhoPintoNeto2006} and scalar particle production \cite{CelaniPintoNetoVitenti2017} have been studied. The background follows from a Wheeler--DeWitt quantization of the homogeneous cosmology, interpreted in terms of de Broglie--Bohm trajectories. Its scale factor is
\begin{equation*}
    a(\eta)=a_b\sqrt{1+\frac{\eta^2}{\eta_b^2}},
\end{equation*}
where $a_b$ is the minimum scale factor and $\eta_b$ sets the duration of the bounce. Although $a(\eta)$ does not approach a constant at large $|\eta|$, the associated scattering potential is short ranged:
\begin{equation*}
    V(\eta)=\frac{a''}{a}
    =\frac{1}{\eta_b^2\bigl(1+\eta^2/\eta_b^2\bigr)^2}
    =O(|\eta|^{-4}).
\end{equation*}
Hence the canonically normalized modes have standard plane-wave asymptotics. The factorization of the corresponding operator excludes negative-energy bound states, and the second trace identity remains applicable despite the nonconstant asymptotic scale factor.

Introducing $x=\eta/\eta_b$, we obtain directly from Eq.~\eqref{eq:tensor_trace2}
\begin{equation}
    \mathcal M_2^{\mathrm{geom}}
    =\frac{\pi}{8\eta_b^3}\int_{-\infty}^{\infty}\frac{dx}{(1+x^2)^4}
    =\frac{5\pi^2}{128\eta_b^3}.
    \label{eq:wdw_bounce_geometric_moment}
\end{equation}
This exact result determines an integrated quantity of the complete particle spectrum without requiring an analytic expression for $n_k$.

An independent check follows from numerical evolution of the rescaled modes. With $\bar k=k\eta_b$, the mode equation \eqref{eq:tensor_mode_finite_contraction} becomes
\begin{equation*}
    \frac{d^2u_{\bar k}}{dx^2}
    +\left[\bar k^2-\frac{1}{(1+x^2)^2}\right]u_{\bar k}=0.
\end{equation*}
Starting from positive-frequency modes in the asymptotic
past, we numerically evolve them through the bounce and
extract the Bogoliubov coefficients in the asymptotic
future. Using the dimensionless momentum $\bar k=k\eta_b$,
we evaluate the second logarithmic spectral (superscript ``spec'' stays for ``spectral'' below) moment
\begin{align}
    \mathcal M_2^{\mathrm{spec}}
    &=
    \int_0^\infty dk\,k^2\ln(1+|\beta_k|^2)
    \nonumber\\
    &=
    \frac{1}{\eta_b^3}
    \int_0^\infty d\bar k\,\bar k^2
    \ln(1+|\beta_{\bar k}|^2)
    \equiv
    \frac{J}{\eta_b^3}.
\end{align}
The dimensionless integral $J$ thus obtained agrees with
the exact geometric prediction
$J_{\mathrm{geom}}=5\pi^2/128$ to a relative accuracy
of order $10^{-7}$, providing a direct numerical
verification of the second trace identity.\footnote{The numerical verification of the trace identity
was performed using Wolfram Mathematica, with
\texttt{NDSolveValue} for solving the mode equations
and \texttt{NIntegrate} for evaluating the spectral integral.} 

For comparison with particle production observables, the late-time physical number and energy densities for one real massless mode are
\begin{equation*}
    \nu_{\mathrm{phys}}=\frac{1}{2\pi^2a^3}\int_0^\infty dk\,k^2n_k,
    \qquad
    \rho_{\mathrm{phys}}=\frac{1}{2\pi^2a^4}\int_0^\infty dk\,k^3n_k.
\end{equation*}
Since $n_k\geq\ln(1+n_k)$, Eq.~\eqref{eq:wdw_bounce_geometric_moment} immediately yields
\begin{equation*}
    \nu_{\mathrm{phys}}\geq\frac{\mathcal M_2}{2\pi^2a^3}
    =\frac{5}{256a^3\eta_b^3}.
\end{equation*}
Similarly, the general inequality
\begin{equation*}
    \int_0^\infty dk\,k^3n_k
    \geq\frac{(9\mathcal M_2)^{4/3}}{12}
\end{equation*}
gives
\begin{equation*}
    \rho_{\mathrm{phys}}
    \geq\frac{(9\mathcal M_2)^{4/3}}{24\pi^2a^4}
    =\frac{1}{24\pi^2a^4\eta_b^4}
      \left(\frac{45\pi^2}{128}\right)^{4/3}.
\end{equation*}
The bounds follow from the logarithmic moment alone and require no pointwise information about $n_k$. They need not be saturated by a spectrum arising from a regular cosmological potential. Table~\ref{tab:wdw_bounce_results} summarizes two distinct
comparisons. The first row compares the geometric and
spectral evaluations of the dimensionless logarithmic
moment $J$, providing a direct numerical verification of
the exact trace identity. The remaining two rows address
a different question: how accurately can the magnitude
of particle production be constrained using only the
information contained in the second logarithmic spectral
moment, without reconstructing the full occupation
spectrum?

To answer this question, we compare our analytical lower
bounds on the number and energy densities with the
corresponding numerical results reported in
Ref.~\cite{CelaniPintoNetoVitenti2017} for the same
cosmological background. The lower bound on the number
density accounts for approximately $29\%$ of its numerical
value, whereas the lower bound on the energy density
accounts for approximately $74\%$. These percentages
quantify how restrictive the respective bounds are,
rather than the accuracy of the trace identity.
In particular, the relatively close agreement in the
case of the energy density demonstrates that knowledge
of a single logarithmic spectral moment can already
provide a quantitatively significant constraint on the
energy carried by the produced particles.

Finally, since the background considered here evolves
over an infinite conformal-time interval and does not
approach static regions, it provides a test of the trace
identity and its consequences for particle production,
but not of the finite-duration bound
\eqref{eq:sharp_tensor_bound}.

\begin{table}[!htbp]
    \centering
    \small
    \begin{tabular}{@{}lccc@{}}
        \toprule
        Dimensionless quantity & Trace result or lower bound & Numerical result & Bound / numerical \\
        \midrule
        $J=\eta_b^3\mathcal M_2$ & $5\pi^2/128\simeq 0.386$ & $0.386$ & -- \\
        $a^3\eta_b^3\nu_{\mathrm{phys}}$ & $0.020$ & $0.067$ & $29\%$ \\
        $a^4\eta_b^4\rho_{\mathrm{phys}}$ & $0.022$ & $0.030$ & $74\%$ \\
        \bottomrule
    \end{tabular}
    \caption{Results for the Wheeler--DeWitt radiation bounce. The geometric moment is exact; its spectral determination agrees to about $10^{-7}$ before rounding. The numerical number and energy densities are taken from Ref.~\cite{CelaniPintoNetoVitenti2017}. All quantities refer to one real propagating degree of freedom.}
    \label{tab:wdw_bounce_results}
\end{table}

\subsection{An asymptotically static bouncing cosmology}
\label{sec:finite_duration_bounce_check}

Our second example is based on the effective bouncing
cosmology with polymer corrections studied in
Ref.~\cite{SaeedNaumanJaved2025}. The corresponding
background is supported by a homogeneous massless scalar
field, and its volume variable $v_b(t)\equiv a_b^3(t)$
evolves according to
\begin{equation*}
    v_b(t)=\frac{\tilde p_\phi}{6}
    \sqrt{27t^2+48\lambda^2},
\end{equation*}
where $\tilde p_\phi>0$ is the conserved scalar-field
momentum and $\lambda>0$ is the polymer quantization
parameter characterizing the discreteness of the volume.
Here we adopt the dimensionless conventions of
Ref.~\cite{SaeedNaumanJaved2025}, with $t$ denoting
cosmic time and an overdot denoting a derivative
with respect to $t$.

To bring this background into the class of cosmological
histories considered in the preceding section, we smoothly
connect the bouncing solution to regions of constant
scale factor in both the past and the future.
Since the explicit form of the matching function is not
provided in Ref.~\cite{SaeedNaumanJaved2025}, we construct
our own interpolation below. The resulting cosmological
history serves as an illustrative example for testing
the derived bounds, rather than as a complete solution
of the underlying gravity--matter theory.

For $r=|t|$, let $v_\tau=v_b(\tau)$, $\dot v_\tau=\dot v_b(\tau)$, and $\ddot v_\tau=\ddot v_b(\tau)$. We take
\begin{equation}
    v_{\mathrm{test}}(t)=
    \begin{cases}
        v_b(r), & 0\leq r\leq\tau,\\
        v_m(s), & \tau<r<\tau+\Delta,\\
        v_i, & r\geq\tau+\Delta,
    \end{cases}
    \qquad s=\frac{r-\tau}{\Delta},
    \label{eq:finite_bounce_piecewise_volume}
\end{equation}
with a plateau value
\begin{equation*}
    v_i=v_\tau+\frac{2\Delta\dot v_\tau}{\pi}.
\end{equation*}
The interpolation is a quintic Hermite polynomial,
\begin{equation*}
    v_m(s)=v_\tau H_{00}(s)+v_iH_{01}(s)
           +\Delta\dot v_\tau H_{10}(s)
           +\Delta^2\ddot v_\tau H_{20}(s),
\end{equation*}
where
\begin{equation*}
    \begin{aligned}
        H_{00}(s)&=1-10s^3+15s^4-6s^5,\\
        H_{01}(s)&=10s^3-15s^4+6s^5,\\
        H_{10}(s)&=s-6s^3+8s^4-3s^5,\\
        H_{20}(s)&=\tfrac12(s^2-3s^3+3s^4-s^5).
    \end{aligned}
\end{equation*}
By construction, $v$, $\dot v$, and $\ddot v$ are continuous at both junctions. This $C^2$ matching avoids the discontinuity in $a''/a$ that would otherwise introduce a slowly decaying ultraviolet tail. We use $\lambda=1$, $\tau=800$, and $\tilde p_\phi=0.99$ as in the representative example of Ref.~\cite{SaeedNaumanJaved2025}; the matching width $\Delta=2$ is our additional choice.

The contraction depth $A$ is defined by Eq.~\eqref{eq:contraction_depth}. For the symmetric background \eqref{eq:finite_bounce_piecewise_volume}, the corresponding depth and total conformal duration are
\begin{equation*}
    A=\frac13\ln\frac{v_i}{v_b(0)},\qquad
    T=\int_{-\tau-\Delta}^{\tau+\Delta}
      \frac{dt}{v_{\mathrm{test}}^{1/3}(t)},
    \qquad T_-=T_+=\frac T2.
\end{equation*}
The value of $T$, rather than the cosmic-time interval, is the quantity entering the sharp bound \eqref{eq:sharp_tensor_bound}.

To evaluate the second moment geometrically, we introduce the cosmic-time Hubble parameter $H_c=\dot a/a=\dot v/(3v)$. Since $d\eta=dt/a$ and $a''/a=a^2(\dot H_c+2H_c^2)$, Eq.~\eqref{eq:tensor_trace2} becomes
\begin{equation*}
    \mathcal M_2^{\mathrm{geom}}
    =\frac\pi8\int_{-\infty}^{\infty}dt\,v_{\mathrm{test}}(t)
      \left[\frac{\ddot v_{\mathrm{test}}}{3v_{\mathrm{test}}}
      -\frac{\dot v_{\mathrm{test}}^2}{9v_{\mathrm{test}}^2}\right]^2.
\end{equation*}
Independently, numerical evolution of Eq.~\eqref{eq:tensor_mode_finite_contraction} between the static regions yields $n_k=|\beta_k|^2$ and the spectral moment defined in Eq.~\eqref{eq:moment_def}. The two determinations agree within $10^{-3}$ relative accuracy in the unrounded results. The particle spectrum is suppressed in the far infrared and ultraviolet and peaks at intermediate momenta of order $10^{-2}$.

The variational function $\mathcal F(A)$, defined in Eq.~\eqref{eq:Fdef}, fixes the least logarithmic moment for the same depth and duration:
\begin{equation*}
    \mathcal M_2^{\mathrm{inf}}=\frac{2\pi}{T^3}\mathcal F(A).
\end{equation*}
For this benchmark, the geometric moment exceeds the infimum by roughly three orders of magnitude. This does not indicate a failure of the bound: the chosen bounce was not designed to minimize particle production at fixed $A$ and $T$. In the decomposition \eqref{eq:tensor_trace2}, most of the geometric moment comes from the $(\mathcal H')^2$ term, reflecting the rapid change of the conformal Hubble parameter near the bounce. The artificial matching regions contribute only a small fraction of $\mathcal M_2$.

As a separate check, define $N_2=\int_0^\infty dk\,k^2n_k$. The general inequality $N_2\geq \mathcal M_2$ captures a substantial fraction of the full integrated number in this example, whereas the bound based solely on $A$ and $T$ is considerably weaker. A less regular, quarter-sine matching changes $\mathcal M_2$ only slightly but can produce a jump in $a''/a$ and a $k^{-4}$ occupation-number tail. Thus the insensitivity of $\mathcal M_2$ to the matching does not imply a comparable insensitivity of the higher spectral moments or of the radiated energy. We don't infer an energy bound specific to the underlying polymer model from this artificially completed background.

Table~\ref{tab:finite_bounce_results} summarizes the
numerical results and illustrates several consequences
of our analytical findings. First, the agreement between
$\mathcal M_2^{\mathrm{geom}}$ and
$\mathcal M_2^{\mathrm{spec}}$ provides an independent
numerical verification of the second trace identity for
a cosmological history with static asymptotic regions.

Second, we compare the logarithmic spectral moment of
this particular background with its smallest possible
value, $\mathcal M_2^{\mathrm{inf}}$, allowed by the same
contraction depth $A$ and conformal duration $T$.
The actual value exceeds the lower bound by a factor
of approximately $670$. This considerable difference
illustrates how strongly particle production can depend
on the detailed time dependence of the background, even
when its depth and duration are fixed. In particular,
approximately $95\%$ of the geometric integral comes
from the $(\mathcal H')^2$ term, reflecting the rapid
variation of the conformal Hubble parameter.

A considerably stronger constraint is obtained when the
full background geometry is known. Indeed, the lower
bound $N_2\geq\mathcal M_2$ accounts for approximately
$87\%$ of the numerically calculated particle-number
integral. Furthermore, the matching regions contribute
only $0.36\%$ of the total logarithmic moment, indicating
that the result is largely insensitive to the introduction
of the static asymptotic regions.

These comparisons demonstrate the complementary roles
of our results: the trace identity provides a quantitatively
restrictive estimate of particle production when the
background geometry is known, whereas the depth--duration
bound establishes an unavoidable minimum quantum response
even when only two integral characteristics of the
cosmological history are specified.

\begin{table}[!htbp]
    \centering
    \small
    \begin{tabular}{@{}lc@{}}
        \toprule
        Quantity & Numerical value \\
        \midrule
        $v_{\min}$ & $1.1$ \\
        $v_i$ & $6.9\times10^{2}$ \\
        Contraction depth $A$ & $2.1$ \\
        Conformal duration $T$ & $2.7\times10^{2}$ \\
        Variational cost $\mathcal F(A)$ & $93$ \\
        Geometric moment $\mathcal M_2^{\mathrm{geom}}$ & $2.0\times10^{-2}$ \\
        Spectral moment $\mathcal M_2^{\mathrm{spec}}$ & $2.0\times10^{-2}$ \\
        Infimum $\mathcal M_2^{\mathrm{inf}}$ & $3.0\times10^{-5}$ \\
        $\mathcal M_2^{\mathrm{geom}}/\mathcal M_2^{\mathrm{inf}}$ & $6.7\times10^2$ \\
        Number integral $N_2$ & $2.3\times10^{-2}$ \\
        $\mathcal M_2/N_2$ & $87\%$ \\
        Fraction from $(\mathcal H')^2$ & $95\%$ \\
        Fraction from matching regions & $0.36\%$ \\
        \bottomrule
    \end{tabular}
    \caption{Finite-duration benchmark with the input parameters specified in the text. The geometric and spectral moments agree within $10^{-3}$ before rounding; the large ratio to the variational infimum measures how far this particular profile lies from the optimum at fixed $A$ and $T$. The matching-region fraction refers only to $\mathcal M_2$.}
    \label{tab:finite_bounce_results}
\end{table}

\section{Conclusion}
\label{sec:summary}

In this work, we have developed a framework for extracting
information about the cosmological history of the Universe
from particle-production spectra, drawing on the connection
between cosmological perturbation theory, one-dimensional
scattering theory, and the mathematical structure of
integrable systems.

Our analysis relies on the well-established mathematical
correspondence between the mode equations of cosmological
scalar and tensor perturbations and one-dimensional\\
Schrodinger
equations
\cite{Garriga:1989jx,Habib:2004hd,Schmidt:2024zpg}.
This correspondence provides the mathematical foundation
for applying scattering theory to cosmological particle
production. The corresponding effective potentials are determined by logarithmic derivatives of the canonical normalization functions and admit a supersymmetric factorization. For the class of regular, positive normalization functions considered here, this factorization ensures the nonnegativity of the associated operators and excludes negative-energy bound states. Consequently, the scattering trace identities can be expressed directly in terms of the continuous particle-production spectra, without additional contributions from discrete bound states.

An essential feature of cosmological reconstruction from
particle-production spectra is the loss of phase information.
While the occupation numbers determine the modulus of the
reflection amplitude, they leave its phase undetermined,
giving rise to a nonuniqueness in the inverse problem.
A particular manifestation of this nonuniqueness is the
expansion--contraction duality recently discussed in
Ref.~\cite{SchmidtFloerchinger:2026}. In the tensor sector
of general relativity, cosmological histories related by
$a(\eta)\leftrightarrow a^{-1}(\eta)$ generate identical
particle-production spectra.

In the present work, we have demonstrated that this
nonuniqueness is not restricted to such discrete
transformations. Exploiting the connection between the
KdV and mKdV equations, we have explicitly constructed
continuous families of distinct, regular cosmological
histories characterized by identical tensor
particle-production spectra. The reconstruction ambiguity
thus acquires a natural interpretation in terms of
isospectral flows associated with integrable systems.

Nevertheless, the absence of phase information does not prevent the extraction of certain integral characteristics of the geometry. Using trace identities, we related logarithmic spectral moments to local functionals of the effective potentials. For physical cosmological perturbation channels, these relations take a particularly simple form owing to the factorization of the corresponding Schrоdinger operators. In the tensor sector of general relativity, the second spectral moment is determined by the positive functional of the conformal Hubble parameter,
\[
\mathcal M_{2,h}
=
\frac{\pi}{8}
\int_{-\infty}^{+\infty}
d\eta\,
\left[
(\mathcal H')^2+\mathcal H^4
\right].
\]
This result establishes an exact relation between the integrated production of tensor quanta and the evolution of the scale factor, without requiring the reconstruction of individual mode functions. Furthermore, in a spatially flat FLRW geometry, this moment is proportional to the spacetime integral of the squared Ricci scalar and determines the imaginary part of the quadratic in–out effective action for physical tensor perturbations. 

The principal quantitative result of this work concerns cosmological histories in which a finite contraction is followed by re-expansion, with the scale factor remaining constant outside a prescribed interval of conformal time. We showed that, for fixed logarithmic contraction depth \(A\) and total duration \(T\), the second tensor moment cannot be made arbitrarily small. In particular, we established the universal lower bound
\[
\mathcal M_{2,h}
\geq
\frac{2\pi}{T^3}\mathcal F(A),
\]
where \(\mathcal F(A)\) is defined by a variational problem involving the minimization of a positive functional subject to a fixed integral of the conformal Hubble parameter. This bound is sharp in the natural relaxed function space and represents the infimum over smooth histories matched to exactly static exterior regions. For shallow contraction, we obtained the expansion
\[
\mathcal F(A)
=
12A^2+\frac{72}{35}A^4+O(A^6).
\]
Thus, for a prescribed duration of contraction and re-expansion, there \textit{exists a strictly positive minimum integrated quantum response in the tensor sector, independent of the detailed shape of the scale factor}. The resulting estimate also yields lower bounds on the mean density of produced tensor quanta and an upper bound on the tensor vacuum-persistence probability.

The analytical results were tested on two explicit cosmological backgrounds. For a radiation bounce arising in the Wheeler–DeWitt framework, we demonstrated agreement between the spectral and geometric evaluations of the second moment to high numerical accuracy. We also showed that knowledge of this moment provides nontrivial lower estimates for the number and energy densities of produced particles without requiring a complete mode-by-mode determination of the particle-production spectrum. The second example, an asymptotically static history with a finite interval of contraction and re-expansion, allowed us to test the universal variational bound directly. Although the actual spectral moment for this history substantially exceeds its minimum admissible value, the result confirms the applicability of the derived inequality and illustrates its independence from the detailed form of the cosmological evolution.

\paragraph{Open problems and outlook.}

The framework developed in this work opens several directions
for further investigation of the inverse problem of cosmological
spectroscopy. One particularly promising direction is the
development of a spectral bootstrap approach, analogous to
the quantum-mechanical bootstrap, where exact relations between
expectation values are supplemented by the fundamental positivity
condition $\langle O^\dagger O\rangle\geq 0$ to constrain
physical observables without explicitly solving the equations
of motion
\cite{HanHartnollKruthoff:2020,BerensteinHulsey:2023,
BerensteinHulsey:2024}.

In our formulation, the trace identities provide exact relations
between spectral moments and integral characteristics of
cosmological evolution, while positivity follows from the
nonnegativity of the particle occupation numbers. Indeed, the
logarithmic spectral moments \eqref{eq:moment_def} are moments
of the positive measure \eqref{eq:spectral_measure}, giving
rise to a Stieltjes moment problem in the variable $k^2$.
For an arbitrary polynomial $P(k^2)$, we have
\begin{align}
    \int_0^\infty |P(k^2)|^2\,d\mu_X(k)&\geq 0,
    &
    \int_0^\infty k^2|P(k^2)|^2\,d\mu_X(k)&\geq 0,
    \nonumber
\end{align}
which requires the Hankel matrices
\begin{align}
    H_{ij}^{(0,X)}
    &=
    \mathcal M_{2(i+j),X},
    &
    H_{ij}^{(1,X)}
    &=
    \mathcal M_{2(i+j+1),X},
    \qquad i,j=0,\ldots,N,
    \nonumber
\end{align}
to be positive semidefinite whenever the corresponding
moments exist. The first nontrivial inequality,
\begin{align}
    \mathcal M_{0,X}\mathcal M_{4,X}
    \geq
    \mathcal M_{2,X}^2,
    \nonumber
\end{align}
also admits a simple statistical interpretation: for
$\mathcal M_{0,X}>0$, the ratio
$\mathcal M_{2,X}/\mathcal M_{0,X}$ determines the mean
squared momentum with respect to the normalized logarithmic
spectral measure, while the difference between the two sides
is proportional to the variance of $k^2$.
Through the trace identities, the resulting hierarchy of
inequalities translates into constraints on the integral
characteristics of cosmological evolution. Related
moment-based methods have been successfully employed in
the study of scattering amplitudes and the reconstruction
of black-hole greybody factors
\cite{BellazziniEtAl:2021,LenziSopuerta:2023a,
AlbercaLenziSopuerta:2026}.

Spectral positivity alone, however, cannot distinguish
cosmological histories with identical particle-production
spectra, nor does it guarantee that a given sequence of
moments can be realized by a regular cosmological geometry.
These limitations motivate the development of a
\textit{multichannel spectral bootstrap}. Although the scalar
and tensor sectors possess their own spectral measures,
their effective potentials originate from a common background
geometry and must be compatible with the same gravity--matter
theory. Combining spectral positivity, exact trace identities,
and dynamical consistency conditions across different sectors
may therefore substantially restrict the space of admissible
cosmological histories. Developing a systematic optimization
procedure, potentially based on semidefinite programming,
and identifying which spectral degeneracies can be lifted
constitute important open problems.

A complementary direction is to extend the present analysis
to dynamically realized nonsingular cosmologies, including
bouncing solutions constructed within Horndeski, beyond
Horndeski, and degenerate higher-order scalar--tensor (DHOST)
theories
\cite{Kobayashi:2016xpl,Ageeva:2021StrongGravity,
Mironov:2018Bounce,Mironov:2020Subluminal,
Ilyas:2020qja,Zhu:2021whu}.
Such an extension requires relaxing the assumption of static
asymptotic regions, establishing appropriate vacuum
prescriptions, and accounting for the nontrivial evolution
of the kinetic and gradient coefficients in both perturbation
sectors. Of particular interest is whether analogues of the
universal lower bounds derived here can be established in
these more general settings, and whether the combined scalar
and tensor response can distinguish dynamically consistent
cosmological histories that remain spectrally indistinguishable
in either sector separately.

Ultimately, these developments may provide a systematic
framework for constraining cosmological evolution directly
from incomplete spectral information, without first solving
the complete inverse scattering problem. Such a framework
would complement existing cosmological bootstrap approaches
\cite{Pajer:2020Boostless,Baumann:2022jpr,
HogervorstPenedonesVaziri:2023}, with the distinctive aim
of constraining the background cosmological history itself.

\section*{Acknowledgments}

The authors are grateful to Dmitry Ageev for useful comments and careful reading of the manuscript. This work was supported by the Russian Science Foundation, Grant No. 26-72-00152.

\end{document}